\documentclass[aps,pra,twocolumn,floatfix]{revtex4-2}
\usepackage[T1]{fontenc}
\usepackage{amsmath,amssymb,amsthm,mathtools,lmodern,microtype,booktabs}
\usepackage{physics2}
\usephysicsmodule{ab,braket,op.legacy}
\usepackage[dvipsnames]{xcolor}
\usepackage[normalem]{ulem}
\usepackage{tikz}
\usetikzlibrary{arrows.meta,positioning,calc}
\usepackage[colorlinks=true,citecolor=blue,urlcolor=blue]{hyperref}
\newcommand{\F}{\mathbb F}
\newcommand{\Id}{\mathbb I}
\newcommand{\cQ}{\mathcal Q}
\newcommand{\cN}{\mathcal N}
\newtheorem{theorem}{Theorem}
\newtheorem{proposition}{Proposition}

\newtheorem{definition}{Definition}
\definecolor{qcol}{RGB}{70,120,190}
\definecolor{rcol}{RGB}{225,140,40}
\definecolor{tcol}{RGB}{60,150,90}

\tikzset{cldraw/.style={}, clokdraw/.style={}, cxdraw/.style={}, cxokdraw/.style={}}

\begin{document}
\title{Absolutely maximally entangled states in composite dimensions beyond product constructions}
\author{Palash Pandya}
\affiliation{Center for Quantum-Enabled Computing, Center for Theoretical Physics, Polish Academy of Sciences, Aleja Lotnik\'{o}w 32/46, 02-668 Warsaw, Poland}
\date{\today}

\begin{abstract}
An absolutely maximally entangled (AME) state has maximally mixed reductions on every
set of at most half the parties. We construct AME states at local dimension $rq$, including cases where no AME state exists at dimension $r$. In these superpositions of product states, interference between branches cancels on every balanced cut. For an odd number of parties, an AME parent with
one extra party can remove every cross term. The other factor then needs only a uniform mixed
state, with one parent branch per vector in its spectral decomposition. At thirteen parties
we construct a six-uniform ternary mixture of minimum rank three. This gives
AME$(13,3q)$ for every prime power $q\geq5$, including AME$(13,15)$, AME$(13,21)$
and AME$(13,24)$. Correlating two logical registers reduces the rank of a six-level
mixture from $48$ to $8$, giving AME$(13,66)$. Together with other seeds, these
constructions cover every $d\geq43$ at thirteen parties. At eleven parties we
construct AME$(11,12)$ by letting the ternary and four-level factors cancel
interference on different cuts. This completes the range $d\geq7$ for eleven parties.
At fifteen and seventeen parties, further seeds, direct constructions
and products give every $d\geq211$ and every $d\geq1525$, respectively.
We also construct AME$(13,26)$ by
Hermite interpolation. Here the two factors cancel interference jointly in the sum
over the traced degrees of freedom. We derive conditions for phase changes that preserve the AME property. At nine
six-level parties we find continuous families of inequivalent states and prove that Kitamura's
state and $210$ further states are locally isolated up to local unitaries.
\end{abstract}
\maketitle

\section{Introduction}
\label{sec:intro}

A pure state of $N$ parties, each with $d$ levels, is absolutely maximally entangled, AME$(N,d)$, if every
reduction to $k=\lfloor N/2\rfloor$ parties is maximally mixed,
\begin{equation}
 \rho_A=\Tr_{A^c}\ketbra{\psi}{\psi}=\frac{\Id_A}{d^{k}},\qquad |A|=k .
 \label{eq:ame}
\end{equation}
Any group of at most half of the parties then sees a completely random state, and all information sits in
correlations with the rest. This makes AME states a resource for quantum secret sharing, perfect
tensors in holographic codes and teleportation between arbitrary groups of
parties~\cite{helwig2012,hubergrassl,survey,limlo2026}. Circuit and analog preparation protocols are available for
selected small AME states~\cite{casas2026,analog2026}. More generally, a density matrix, pure or mixed, is called
$k$-uniform when all its $k$-party reductions are maximally mixed~\cite{scott,goyeneche2014}. An AME state is a
pure $\lfloor N/2\rfloor$-uniform state.

For which $N$ and $d$ AME states exist is a long-standing question, collected in the table of Huber and
Wyderka~\cite{ame_table}. When $d=q$ is a prime power, Reed--Solomon codes give AME$(N,q)$ for all
$N\leq q+1$~\cite[Theorem~2]{helwigcui}, and for odd $q$ the range extends to $N\leq2q$~\cite[Theorem~1]{hz}. Composite
dimensions are harder. If $d=rq$, the tensor product of an AME$(N,r)$ and an AME$(N,q)$ state is
AME$(N,d)$~\cite{helwig2013,shi2021masking}, but this needs both factors. For $r=2$ this fails at once: AME
states of qubits exist only for $N=2,3,5,6$~\cite{higuchi,scott,rains,hgs7}. For $r=3$ there is no AME$(N,3)$
for $N=8$, $12\leq N\leq14$ and $N\geq16$~\cite[Sec.~IX]{shadowbounds}, and the cases $N=11,15$ are
open~\cite{ame_table}. Standard six-dimensional Pauli stabilizer states and pure $\mathbb Z_6$ graph states
factor, up to local changes of basis, into binary and ternary parts and inherit the qubit
obstruction~\cite{looi,cha,dahbi}. Independently, canonical $\mathbb Z_d$ graph states with even $d$ cannot be
AME when $N$ is divisible by four~\cite{wojcik2026}.
Whenever AME$(N,2)$ or AME$(N,3)$ is missing, an AME$(N,2q)$ or AME$(N,3q)$ state therefore cannot be a product
of a state of all small registers and a state of all large registers.

Two kinds of construction go beyond such products. The first superposes product branches. Shi, Zhang, Zhao and
Li paired logical states of the Steane code with odd-dimensional graph states to obtain AME$(7,6)$ and, more
generally, AME$(7,2q)$~\cite{shi7}. Kitamura's AME$(11,10)$ state~\cite{kitamura} and the AME$(9,10)$ state of the
Atlas library~\cite{atlas}, reported in Ref.~\cite{h1}, pair several qubit states with five-level states whose cross terms vanish. In
Ref.~\cite{coupled} we turned this into explicit families AME$(N,2q)$ for odd $N$ and large odd prime powers $q$,
and completed the classification at nine parties. The second kind uses a single phase formula. Kitamura found an
AME$(9,6)$ state in which every amplitude has the same modulus and the phase is a sign times a power of
$e^{2\pi i/3}$, and proved it in Lean by a cancellation certificate~\cite{kitamura96}. Hontarenko and
\.{Z}yczkowski described the six-level states of Shi et al.\ and Kitamura through complex Hadamard blocks and
fractional Latin squares~\cite{hzlatin}.

Trace out the complement of any set of
$k=\lfloor N/2\rfloor$ parties. In a superposition of product branches, each pair of branches
contributes a product of two partial traces. The constructions differ in what makes these
contributions disappear (Fig.~\ref{fig:picture}).

Suppose one factor makes every cross term vanish on every cut. For odd $N$, we can arrange
this by projecting one party of an AME state on $N+1$ parties. A parent of local dimension $q$
supplies $q$ branches. Each eigenvector of a $k$-uniform mixture on the other factor needs
one of them (Theorem~\ref{thm:coupling}). This turns the existence question into a rank
problem. At thirteen parties a pure state of qutrits cannot be six-uniform.
We show that three is the minimum rank of a six-uniform ternary mixture and
construct one that attains it. Pairing its three eigenvectors with parent branches
gives AME$(13,3q)$ for every prime power $q\geq5$. The three smallest choices,
$q=5,7,8$, give AME$(13,15)$, AME$(13,21)$ and AME$(13,24)$.

The two factors can also share the task of cancelling interference. For AME$(11,12)$
the ternary factor leaves only $30$ of the $462$ five-party sets on which
interference could survive. We choose the four-level factor to remove it on
all $30$. This construction fills the remaining gap in the eleven-party range
$d\geq7$.

Dividing the cuts between the factors also reduces the number of parent branches. For AME$(11,30)$
we merge branches of a six-level mixture by letting the qubits remove interference
on some cuts and the qutrits on the rest. At thirteen parties we determine which
correlations between two logical registers are invisible on every six-party set.
The resulting low-rank mixtures help cover every $d\geq43$ (Table~\ref{tab:new}).

Finally, the contributions to a matrix entry can cancel even when they survive individually.
Section~\ref{sec:mixed} shows how this happens in the mixed-phase construction of
AME$(13,26)$ and how the parent construction fits into the same phase formula.
The cancellation equations also let us ask whether a solution can move continuously
through inequivalent AME states. At seven and nine six-level parties we can test this
question directly (Sec.~\ref{sec:freedom}).

\section{How interference between branches disappears}
\label{sec:picture}

Let each party hold an $r$-level system and a $q$-level system, identified with one $rq$-level system by
$\ket{b}_r\ket{j}_q\leftrightarrow\ket{qb+j}_{rq}$. A reduction to a set $A$ keeps both systems of every party
in $A$. Consider a superposition of product branches,
\begin{equation}
 \ket{\Psi}=\sum_\mu\sqrt{\lambda_\mu}\,\ket{u_\mu}\otimes\ket{v_\mu},
 \label{eq:branches}
\end{equation}
where $u_\mu$ are $N$-party states of the small systems, $v_\mu$ of the large ones, and $\lambda_\mu$ are
probabilities. Its reduction to $A$ is
\begin{equation}
 \rho_A=\sum_{\mu,\nu}\sqrt{\lambda_\mu\lambda_\nu}\;
 \Tr_{A^c}\ketbra{u_\mu}{u_\nu}\otimes\Tr_{A^c}\ketbra{v_\mu}{v_\nu}.
 \label{eq:reduction}
\end{equation}
The terms with $\mu=\nu$ are diagonal in the branch indices. For $\mu\neq\nu$, the partial traces
$\Tr_{A^c}\ketbra{u_\mu}{u_\nu}$ and $\Tr_{A^c}\ketbra{v_\mu}{v_\nu}$ will be called off-diagonal blocks in the
branch indices. Their tensor products are the interference terms. For $\Psi$ to be AME, the full sum must
equal the maximally mixed state on every cut. Related constructions combine classical MDS codewords with uniform
quantum bases~\cite{raissi2020}, or build uniform states of parties with unequal local dimensions from codes and
phase matrices~\cite{heterogeneous2023}.

\begin{figure*}[t]
\centering
\begin{tikzpicture}[x=1cm,y=1cm,font=\footnotesize,
 heading/.style={font=\small\bfseries,anchor=west},
 subheading/.style={anchor=west,text=black!70},
 lab/.style={anchor=north,align=center},
 result/.style={font=\footnotesize\bfseries,align=center}]
\newcommand{\mat}[4]{%
 \pgfmathsetseed{#4}%
 \foreach \i in {0,...,3}{\foreach \j in {0,...,3}{%
  \pgfmathsetmacro{\s}{int(15+70*rnd)}%
  \fill[#3!\s] ({#1-0.4+0.2*\i},{#2+0.2-0.2*\j}) rectangle ++(0.2,0.2);}}%
 \draw[#3!80!black,line width=0.5pt] ({#1-0.4},{#2-0.4}) rectangle ({#1+0.4},{#2+0.4});}
\newcommand{\anymat}[3]{%
 \draw[#3,dashed,fill=#3!12,line width=0.8pt] ({#1-0.4},{#2-0.4}) rectangle ({#1+0.4},{#2+0.4});
 \node[text=#3!80!black] at (#1,#2) {any};}
\newcommand{\zmat}[3]{%
 \draw[#3,line width=1.1pt,fill=white] ({#1-0.4},{#2-0.4}) rectangle ({#1+0.4},{#2+0.4});
 \node[text=#3!80!black,font=\small\bfseries] at (#1,#2) {$0$};}
\newcommand{\entmat}[4]{%
 \pgfmathsetseed{#3}%
 \foreach \i in {0,...,2}{\foreach \j in {0,...,2}{%
  \pgfmathsetmacro{\s}{int(10+45*rnd)}%
  \fill[black!\s] ({#1-0.5+\i/3},{#2+0.5-(\j+1)/3}) rectangle ++(1/3,1/3);}}%
 \draw[black!70,line width=0.5pt] ({#1-0.5},{#2-0.5}) rectangle ({#1+0.5},{#2+0.5});
 \node[draw=black,line width=1pt,fill=white,minimum size=1/3*1cm,inner sep=0pt,font=\small\bfseries]
  at ({#1+1/3},#2) {#4};}
\path[use as bounding box] (-0.1,-0.45) rectangle (17.55,5.25);
\draw[black!18] (5.65,0.0) -- (5.65,5.1);
\draw[black!18] (11.65,0.0) -- (11.65,5.1);

\node[heading] at (0,5) {(a) One block vanishes};
\node[subheading] at (0,4.55) {Coupled construction};
\node[align=center] at (2.6,3.98) {All cross terms, on every cut};
\anymat{0.85}{3.0}{rcol}
\node[font=\large] at (1.9,3.0) {$\otimes$};
\zmat{2.95}{3.0}{qcol}
\node[font=\large] at (3.9,3.0) {$=$};
\zmat{4.82}{3.0}{black}
\node[lab] at (0.85,2.5) {small\\factor};
\node[lab] at (2.95,2.5) {large\\factor};
\node[lab] at (4.82,2.5) {cross\\term};
\node[align=center,text=black!70] at (2.6,1.22)
 {The small factor's mixture\\supplies the uniform diagonal part.};
\node[result] at (2.6,-0.2) {Zero before adding terms};

\begin{scope}[xshift=6cm]
\node[heading] at (0,5) {(b) Either block vanishes};
\node[subheading] at (0,4.55) {Merged seed for AME$(11,30)$};
\node[anchor=west] at (0.15,3.98) {$333$ cuts};
\node[anchor=west] at (0.15,1.78) {Other $129$ cuts};
\foreach \y in {3.0,1.0}{
 \node[font=\large] at (1.9,\y) {$\otimes$};
 \node[font=\large] at (3.9,\y) {$=$};
 \zmat{4.82}{\y}{black}
 \node[lab] at (0.85,\y-0.5) {qubit};
 \node[lab] at (2.95,\y-0.5) {qutrit};
 \node[lab] at (4.82,\y-0.5) {cross term};}
\zmat{0.85}{3.0}{rcol}
\anymat{2.95}{3.0}{tcol}
\draw[rcol,line width=0.8pt,fill=rcol!12] (0.45,0.6) rectangle (1.25,1.4);
\node[text=rcol!80!black] at (0.85,1.0) {$\neq0$};
\zmat{2.95}{1.0}{tcol}
\node[result] at (2.6,-0.2) {Zero before adding terms};
\end{scope}

\begin{scope}[xshift=12cm]
\node[heading] at (0,5) {(c) Contributions cancel};
\node[subheading] at (0,4.55) {Mixed-phase state};
\draw[black!55,line width=0.6pt]
 (0.30,3.61) -- (0.30,3.73) -- (3.50,3.73) -- (3.50,3.61);
\node[align=center] at (1.9,4.02) {Trace out $j\in A^c$};
\entmat{0.85}{3.0}{5}{$+$}
\node[font=\large] at (1.9,3.0) {$+$};
\entmat{2.95}{3.0}{8}{$-$}
\node[font=\large] at (3.9,3.0) {$=$};
\entmat{4.82}{3.0}{13}{$0$}
\node[lab] at (0.85,2.4) {$x_j=0$\\sign $+1$};
\node[lab] at (2.95,2.4) {$x_j=1$\\sign $-1$};
\node[lab] at (4.82,2.4) {one entry\\of $\rho_A$};
\node[align=center,text=black!70] at (2.6,1.0)
 {After the $q$-level sum survives,\\summing over $x_j$ gives\\$t+(-t)=0$.};
\node[result] at (2.6,-0.2) {Zero after adding terms};
\end{scope}
\end{tikzpicture}
\caption{Where interference disappears. In (a) and (b), squares represent off-diagonal blocks after tracing the
complement of $A$, and $\otimes$ combines the factors. A square marked $0$ vanishes. A dashed square marked
``any'' is unrestricted and may also vanish. (a) The large factor removes every cross term on every cut.
(b) The merged six-level seed uses the qubit zero on $333$ cuts and the qutrit zero on the other $129$, before
coupling to a five-level parent. (c) For an entry surviving the $q$-level sum, the sum over a traced binary digit $x_j$ whose factor in
Eq.~(\ref{eq:product}) vanishes pairs contributions with signs $+1$ and $-1$ at $x_j=0$ and $1$. Only the outlined off-diagonal entry, of
magnitude $|t|$ in each contribution, is shown cancelling. Other entries and the shading are schematic. AME also requires the diagonal sum to be maximally mixed.}
\label{fig:picture}
\end{figure*}
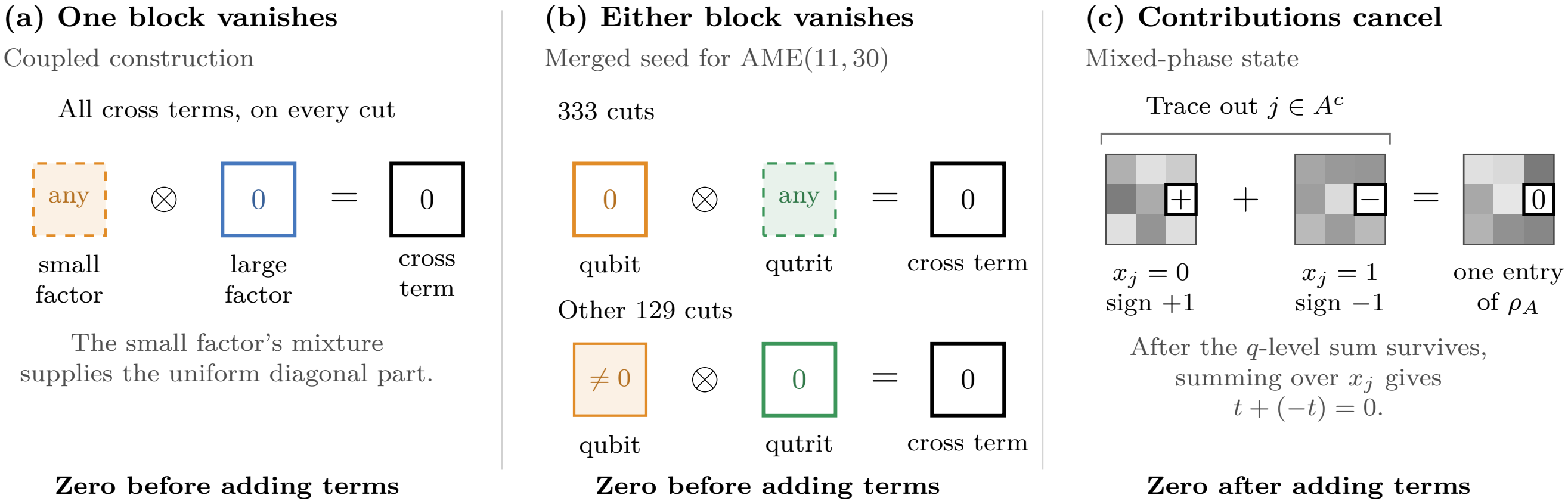

Figure~\ref{fig:picture} distinguishes three ways to obtain the required reduction.

\emph{One factor removes all cross terms.}
Suppose the $q$-level partial trace in Eq.~\eqref{eq:reduction} equals
$\delta_{\mu\nu}\Id_A/q^k$ on every cut. The reduction becomes
$\big(\sum_\mu\lambda_\mu\Tr_{A^c}\ketbra{u_\mu}{u_\mu}\big)\otimes\Id_A/q^k$.
Only the mixture of the $u_\mu$ must be $k$-uniform. Its individual branches need
neither be AME nor be mutually orthogonal.

\emph{The factors divide the cuts.}
For a given pair of branches it suffices that either partial trace vanish.
The factor responsible may change with the cut. We use this freedom both to
combine branches of a mixture and to construct a pure state directly.

\emph{Contributions cancel in the sum.}
In a mixed-phase state the branches are labelled by binary strings.
Summing over the traced $q$-level digits removes some coherences.
For a surviving entry, contributions from different binary strings can have
opposite signs and sum to zero. Section~\ref{sec:mixed} gives the test for this last step.

We begin with panel~(a), where the two factors can be chosen independently.

\section{\texorpdfstring{Coupling a uniform mixture to an AME parent}{Coupling a uniform mixture to an AME parent}}
\label{sec:coupling}

\subsection{\texorpdfstring{One parent branch per eigenvector}{One parent branch per eigenvector}}

Branches with maximally mixed diagonal blocks and vanishing off-diagonal blocks come from an AME state with one more
party~\cite{rains1998we,hubergrassl,shi2021masking,antipin,coupled}. Let $\Phi$ be AME$(N+1,q)$ on $N$ physical
parties and one reference, and project the reference onto basis states, $\ket{v_\mu}=\sqrt
q\,\bra{\mu}_{\rm ref}\ket{\Phi}$. For $N=2k+1$, the reference together with any $k$ physical parties forms at most
half of the $N+1$ parties, so its reduction is maximally mixed. Read in the basis of the reference, this says
exactly that the $q$ projected states have maximally mixed diagonal blocks and vanishing off-diagonal blocks on every
$k$-set~\cite[App.~A]{coupled}. We call $\Phi$ the parent. It supplies up to $q$ such branches. The parents
used in this paper and their sources are listed in Table~\ref{tab:parents} of Appendix~\ref{app:parents}.

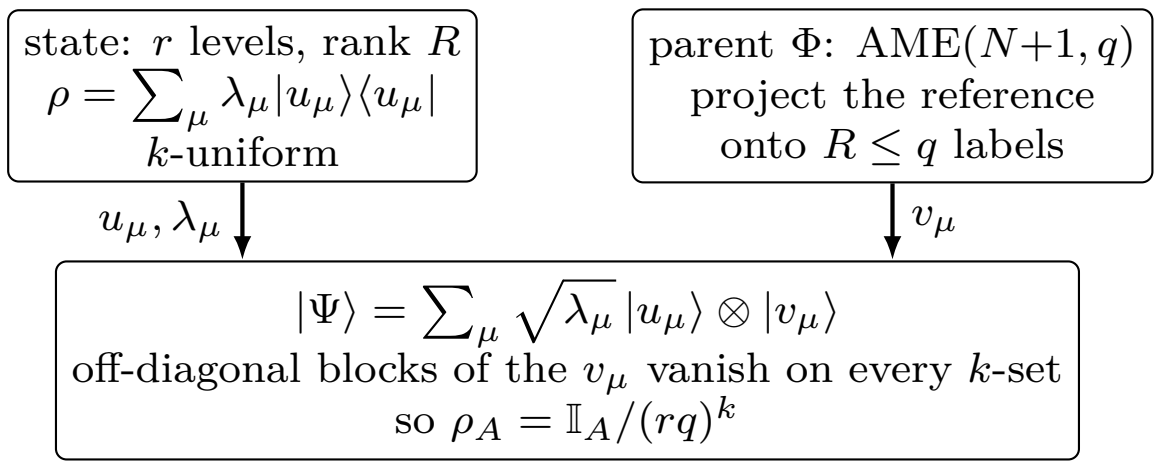
\begin{figure}[t]
\centering
\begin{tikzpicture}[font=\footnotesize,box/.style={draw,rounded corners=2pt,align=center,inner sep=3pt},
 arr/.style={-{Latex[length=1.6mm]},thick}]
 \node[box] (s) at (0,0) {state: $r$ levels, rank $R$\\ $\rho=\sum_\mu\lambda_\mu\ketbra{u_\mu}{u_\mu}$\\ $k$-uniform};
 \node[box] (p) at (4.3,0) {parent $\Phi$: AME$(N{+}1,q)$\\ project the reference\\ onto $R\leq q$ labels};
 \node[box] (o) at (2.15,-1.75) {$\ket\Psi=\sum_\mu\sqrt{\lambda_\mu}\,\ket{u_\mu}\otimes\ket{v_\mu}$\\
 off-diagonal blocks of the $v_\mu$ vanish on every $k$-set\\ so $\rho_A=\Id_A/(rq)^k$};
 \draw[arr] (s.south) -- (s.south |- o.north) node[midway,left] {$u_\mu,\lambda_\mu$};
 \draw[arr] (p.south) -- (p.south |- o.north) node[midway,right] {$v_\mu$};
\end{tikzpicture}
\caption{The coupling of Theorem~\ref{thm:coupling}. Each eigenvector of the small-factor mixture is paired with
one projected branch of the parent. The weights $\lambda_\mu$ may be unequal. The rank $R$ decides how many parent
branches are needed, and hence the smallest usable $q$.}
\label{fig:coupling}
\end{figure}

On the small side a $k$-uniform mixture is all that is needed. Diagonalizing it gives orthonormal $u_\mu$ and
probabilities $\lambda_\mu$, and Eq.~\eqref{eq:branches} with one parent branch per eigenvector gives an AME
state (Fig.~\ref{fig:coupling}). We call the mixture the seed.
\begin{theorem}\label{thm:coupling}
Let $N=2k+1$. If there is a $k$-uniform density matrix of $N$ parties with local dimension $r$ and rank $R$, and an
AME$(N+1,q)$ state with $q\geq R$, then an AME$(N,rq)$ state exists.
\end{theorem}
\begin{proof}
Write the seed as $\rho=\sum_{\mu=1}^R\lambda_\mu\ketbra{u_\mu}{u_\mu}$ with orthonormal $u_\mu$, and take $R$
projected branches $v_1,\ldots,v_R$ of the parent, which is possible because $R\leq q$. They satisfy
$\Tr_{A^c}\ketbra{v_\mu}{v_\nu}=\delta_{\mu\nu}\Id_A/q^k$ on every $k$-party set $A$, and taking the trace shows
that they are orthonormal. Define $\Psi$ by Eq.~\eqref{eq:branches}. Its norm is $\sum_\mu\lambda_\mu=1$. For every
$k$-party set $A$, Eq.~\eqref{eq:reduction} gives
$\rho_A=\big(\sum_\mu\lambda_\mu\Tr_{A^c}\ketbra{u_\mu}{u_\mu}\big)\otimes\Id_A/q^k=\Tr_{A^c}\rho\otimes\Id_A/q^k
=\Id_A/(rq)^k$, because $\rho$ is $k$-uniform. Since $k=\lfloor N/2\rfloor$, the state $\Psi$ is AME$(N,rq)$.
\end{proof}
For qubits, $r=2$, with arbitrary probabilities this is Proposition~II.1 of Ref.~\cite{coupled}, following
Refs.~\cite{shi7,kitamura}, and the identity behind it holds in any dimension~\cite{antipin}.
Theorem~\ref{thm:coupling} extends this mechanism to general $r$ and spectrum. It shows that the small factor
enters only through the rank of a uniform mixture. The proof uses neither a field structure nor a flat spectrum,
nor that $r$ and $q$ are coprime, and $q$ need not be a prime power. Within this mechanism the condition
$q\geq R$ cannot be relaxed. The bound concerns the number $K$ of orthonormal $q$-level branches satisfying
$\Tr_T\ketbra{v_\mu}{v_\nu}=\delta_{\mu\nu}\Id_A/q^k$ on every $k$-party set $A$, where $T=A^c$. It is a
property of the branches and does not depend on their weights. Purifying their equal mixture and applying strong
subadditivity to a split into $k$, $k$ and $1$ parties gives $K\leq q$~\cite{coupled}. For even $N$, at most one
branch can satisfy this condition with $k=N/2$. Across a balanced cut, each branch has a coefficient matrix
proportional to a unitary, so the partial trace between two distinct branches cannot vanish.

Pure AME states have rank one. When AME$(N,r)$ does not exist, a lower-rank $k$-uniform mixture requires fewer parent branches. Uniform mixtures have been constructed
from Pauli operators and from orthogonal arrays~\cite{klobus2019mixed,zhang2024mixed}, but for coupling their rank
is what matters.

\subsection{\texorpdfstring{Finding low-rank uniform mixtures}{Finding low-rank uniform mixtures}}

\emph{An isolated party.} If $g$ is AME$(2k,r)$, then $\Id_r/r$ on one extra party times $\ketbra gg$ is
$k$-uniform on $2k+1$ parties, with rank $r$. For qutrits this gives a rank-three seed at eleven parties from
AME$(10,3)$. A rank-three eleven-qutrit mixture of this uniformity was also obtained earlier from orthogonal
arrays~\cite{zhang2024mixed}.

\emph{Stabilizer mixtures.} For prime local dimension $p$, a stabilizer code projector with code space of
dimension $p^\kappa$, normalized to trace one, has rank $p^\kappa$. It is $k$-uniform exactly when every
nonidentity stabilizer acts on more than $k$ parties. Every such mixture is the reduction of a graph state on
$N+\kappa$ vertices, of which $\kappa$ are reference vertices that are traced out~\cite{bahramgiri,ketkar2006}.
Uniformity becomes a rank condition on the adjacency matrix: for every set $A$ of $k$ physical vertices, the block
connecting $A$ to all other vertices, references included, must have rank $k$.
\begin{proposition}\label{prop:seeds}
There are $6$-uniform ternary stabilizer mixtures of $13$ parties with rank $3$, $7$-uniform ternary stabilizer
mixtures of $15$ parties with rank $9$, and $6$-uniform four-level mixtures of $13$ parties with rank $4$.
\end{proposition}
The seed data are given in Appendix~\ref{app:seeds}.

\emph{Hermitian codes.} For prime $r$, let $C\subset\F_{r^2}^N$ be an $\F_{r^2}$-linear code of dimension $(N-\kappa)/2$
that is self-orthogonal for the Hermitian form $\sum_jx_jy_j^{\,r}$.
In a basis $\{1,\theta\}$ over $\F_r$, write $x=a+b\theta$ and $y=a'+b'\theta$, and put $\bar x=x^r$.
Then $\sum_j(x_j\bar y_j-\bar x_jy_j)=(\theta-\bar\theta)\sum_j(b_ja'_j-a_jb'_j)=0$,
and $\theta-\bar\theta\neq0$. The Pauli labels are therefore isotropic and give $N-\kappa$ independent commuting
stabilizer generators~\cite{ketkar2006}.
The code projector divided by $r^\kappa$ is a mixture of rank $r^\kappa$,
and it is $k$-uniform when every nonzero word of $C$ has weight greater than $k$. We searched this class with $N$,
$r$ and $k$ as the only inputs, by sampling and annealing generator matrices that keep the Hermitian form zero.
At $N=13$ and $r=3$ we found a Hermitian self-orthogonal $[13,6,7]_9$ code, hence the rank-three seed of
Proposition~\ref{prop:seeds}.
It is generated by the orbits of two words under a semilinear symmetry of order four
(Appendix~\ref{app:seeds}).
As a quantum code it is a pure $[[13,1,5]]_3$ code. Codes with these parameters were known~\cite{grassl13one}, but the
recorded one has stabilizers of weight five and is not $6$-uniform. What the seed needs is stabilizer minimum weight seven.

\emph{Lower bounds on the rank.} Weight distributions of a $k$-uniform mixture obey the quantum MacWilliams
identity and shadow inequalities~\cite{rains,shadowbounds}. Linear programming on these quantities bounds the
parameters of pure $k$-uniform states~\cite{ning2026lp}. For mixtures we work with average marginal purities and
add constraints that follow from a bounded rank, among them $\Tr\rho^2\geq1/R$. Exact rational certificates then give lower bounds, for instance rank at least $3$ for ternary
mixtures at thirteen parties, and they reproduce the qubit bounds of Ref.~\cite{coupled}. The program and the
certificates are given in Appendix~\ref{app:lp}. At thirteen parties the ternary rank meets the lower bound (Table~\ref{tab:bounds}).

For a composite seed we can take a product of two uniform mixtures.
This preserves uniformity but multiplies the ranks. We next ask how many branches
we can save by correlating the factors.
\subsection{\texorpdfstring{Sharing the cancellation at eleven parties}{Sharing the cancellation at eleven parties}}
\label{sec:thirty}

\emph{Merging six branches into three.}
For AME$(11,30)$ we want to couple a six-level seed to an AME$(12,5)$ parent.
The product of a rank-two qubit mixture and a rank-three qutrit mixture would need
six branches. The parent supplies only five.

Consider two orthonormal branches of an equal mixture. If their off-diagonal block
vanishes on every five-party set, their normalized equal superposition can replace
the pair with its combined weight. All five-party reductions stay unchanged.
For product branches it suffices that either factor have a vanishing block on each
cut, as in Fig.~\ref{fig:picture}(b).

At eleven parties take the two qubit branches $u_0,u_1$ obtained by projecting the reference qubit of a
twelve-qubit graph state whose eleven-qubit reductions are $5$-uniform, and the qutrit states
$w_{a,b}=Z^{a\theta+b e_0}\ket{G_3}$ for $a\in\F_2$, $b\in\F_3$. Here $G_3$ is AME$(10,3)$ with an isolated qutrit
at party $0$, and $Z$ is the qutrit phase operator applied to each party with exponents given by a vector
$\theta\in\F_3^{11}$. The qubit off-diagonal block $\Tr_{A^c}\ketbra{u_0}{u_1}$ vanishes on $333$ of the $462$ five-party
cuts, and the qutrit off-diagonal blocks $\Tr_{A^c}\ketbra{w_{0,b}}{w_{1,b}}$ vanish on all $129$ cuts where the qubit
off-diagonal block does not (Fig.~\ref{fig:picture}b). The merged six-level vectors
$h_b=(u_0\otimes w_{0,b}+u_1\otimes w_{1,b})/\sqrt2$ therefore form a $5$-uniform mixture of rank three. Coupling
it to three branches of an AME$(12,5)$ parent~\cite{bb} gives the state
\begin{equation}
 \ket{\Psi_{30}}=\frac1{\sqrt6}\sum_{a\in\F_2}\sum_{b\in\F_3}\ket{u_a}\otimes\ket{w_{a,b}}\otimes\ket{v_b}
\end{equation}
of eleven $30$-level parties. Enumerating all $3^{10}$ vectors $\theta$ with $\theta_0=1$ and testing the $129$
cuts gives $32$ that work. The graphs, one such $\theta$ and the $129$ cuts are listed in
Appendix~\ref{app:thirty}.

\emph{Applying the same test to a pure state.}
For AME$(11,12)$ we can divide the cuts directly between a ternary and a four-level
factor. We cannot use the preceding parent prescription with three four-level
branches satisfying its conditions on every cut (Appendix~\ref{app:coverage}).
Instead we pair a basis of a rank-three ternary seed with three Pauli translates of
an AME$(11,4)$ state. The ternary factor can contribute interference on only $30$
of the $462$ five-party sets. The four-level test selects $105$ sets, disjoint from
those $30$. Thus every cross term vanishes, and the diagonal terms give $\Id/12^5$. No construction of AME$(11,12)$ was previously known.
The AME$(7,2q)$ states of Shi et al.~\cite{shi7} divide the cuts in the
same way with two branches. They pair the two logical states of the Steane code
with two phase translates of an AME$(7,q)$ state. The binary factor can leave
interference only on the seven triples of the Fano plane, and there the odd
factor removes it.
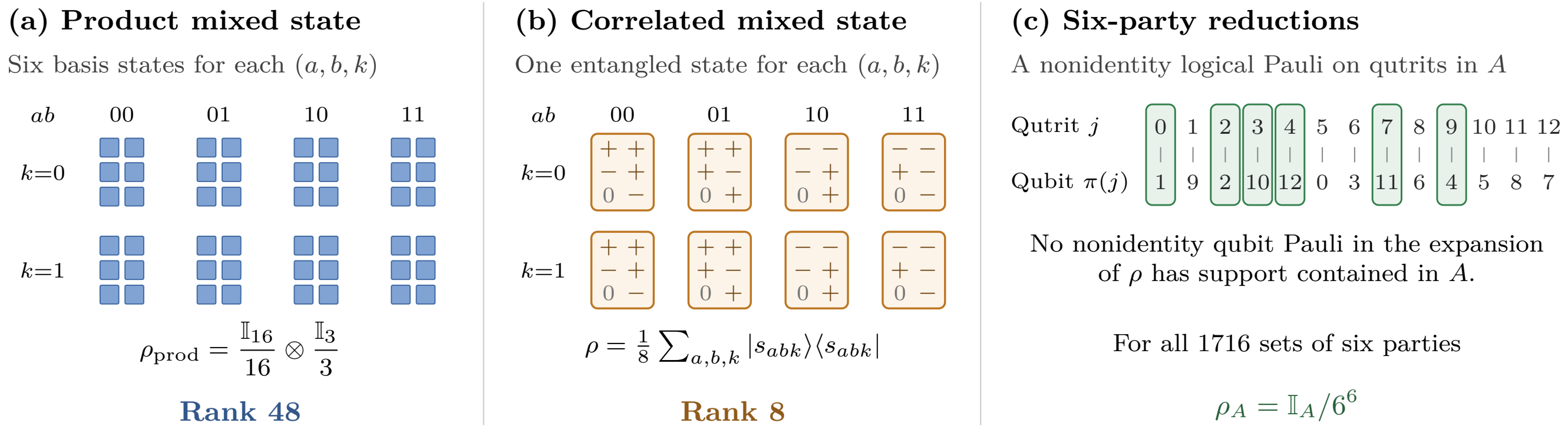
\begin{figure*}[t]
\centering
\begin{tikzpicture}[x=1cm,y=1cm,font=\footnotesize,
 hd/.style={font=\small\bfseries,anchor=west,inner sep=0pt},
 sub/.style={text=black!75,anchor=west,inner sep=0pt},
 tinylabel/.style={font=\scriptsize,inner sep=0pt},
 res/.style={font=\small\bfseries,inner sep=0pt}]
\path[use as bounding box] (0,0) rectangle (17.55,4.85);
\draw[black!20] (5.38,.05)--(5.38,4.8) (10.96,.05)--(10.96,4.8);
\node[hd] at (.03,4.57) {(a) Product mixed state};
\node[sub] at (.03,4.08) {Six basis states for each $(a,b,k)$};
\node[hd] at (5.72,4.57) {(b) Correlated mixed state};
\node[sub] at (5.72,4.08) {One entangled state for each $(a,b,k)$};
\foreach \offset in {0,5.62}{
 \begin{scope}[shift={(\offset,0)}]
 \node[tinylabel] at (.43,3.54) {$ab$};
 \foreach \h/\aa/\bb in {0/0/0,1/0/1,2/1/0,3/1/1}{
  \pgfmathsetmacro{\xx}{1.32+1.09*\h}
  \node[tinylabel] at (\xx,3.54) {$\aa\bb$};
  \foreach \kk in {0,1}{
   \pgfmathsetmacro{\yy}{2.89-1.10*\kk}
   \ifnum\h=0 \node[tinylabel] at (.43,\yy) {$k{=}\kk$};\fi
   \begin{scope}[shift={(\xx,\yy)}]
    \ifdim\offset pt=0pt
     \foreach \l in {0,1}{\foreach \t in {0,1,2}{
      \filldraw[draw=qcol!85!black,fill=qcol!68,rounded corners=.45pt,line width=.35pt]
        ({.28*\l-.245},{.275-.275*\t-.105}) rectangle ++(.21,.21);
     }}
    \else
     \draw[rcol!84!black,fill=rcol!10,rounded corners=2pt,line width=.65pt]
        (-.35,-.43) rectangle (.35,.43);
     \foreach \t/\l/\signbit in {0/0/\aa,0/1/\aa,1/0/{1+\bb},1/1/\bb,2/1/{1+\aa+\bb}}{
      \pgfmathtruncatemacro{\minusbit}{mod(\signbit,2)}
      \node[tinylabel,text=rcol!50!black] at ({.31*\l-.155},{.257-.257*\t})
       {\ifnum\minusbit=0 $+$\else $-$\fi};
     }
     \node[tinylabel,text=black!55] at (-.155,-.257) {$0$};
    \fi
   \end{scope}
  }
 }
 \end{scope}
}
\node at (2.65,.91) {$\rho_{\rm prod}=\dfrac{\Id_{16}}{16}\otimes\dfrac{\Id_3}{3}$};
\node at (8.18,.91) {$\rho=\tfrac{1}{8}\sum_{a,b,k}|s_{abk}\rangle\langle s_{abk}|$};
\node[res,text=qcol!72!black] at (2.65,.21) {Rank 48};
\node[res,text=rcol!64!black] at (8.18,.21) {Rank 8};
\node[hd] at (11.29,4.57) {(c) Six-party reductions};
\node[sub] at (11.29,4.08) {A nonidentity logical Pauli on qutrits in $A$};
\foreach \j/\p/\sel in {0/1/1,1/9/0,2/2/1,3/10/1,4/12/1,5/0/0,6/3/0,7/11/1,8/6/0,9/4/1,10/5/0,11/8/0,12/7/0}{
 \begin{scope}[shift={({12.98+.363*\j},0)}]
 \ifnum\sel=1
  \draw[tcol!85!black,fill=tcol!12,rounded corners=2pt,line width=.55pt]
    (-.163,2.52) rectangle (.163,3.65);
 \fi
 \draw[black!45] (0,3.17)--(0,3.0);
 \foreach \y/\v in {3.4/\j,2.775/\p}{
  \node[tinylabel,text=black!85] at (0,\y) {$\v$};
 }
 \end{scope}
}
\node[tinylabel,anchor=west] at (11.29,3.4) {Qutrit $j$};
\node[tinylabel,anchor=west] at (11.29,2.775) {Qubit $\pi(j)$};
\node[align=center] at (14.4,1.90) {No nonidentity qubit Pauli in the expansion\\of $\rho$ has support contained in $A$.};
\node[align=center] at (14.4,.95) {For all 1716 sets of six parties};
\node[text=tcol!63!black,font=\small] at (14.4,.27) {$\rho_A=\Id_A/6^6$};
\end{tikzpicture}
\caption{Reducing the rank of a six-uniform mixed state on thirteen parties. Each group of three rows and two columns
is labelled by $(a,b,k)$. The rows correspond to the qutrit label $t$ and the columns to the qubit label $\ell$.
(a) Each square represents a separate product basis state.
(b) Each box represents one entangled state. The symbols indicate the signs and zeros of $D_{ab}V$. Both mixtures have the same maximally mixed logical marginals.
(c) Each column pairs a qutrit with a qubit. The six outlined columns show one of the 120 sets supporting
a nonidentity logical Pauli of the ternary code. The permutation $\pi$ ensures that none of these sets
supports a nonidentity qubit Pauli from the expansion of the correlated state.}
\label{fig:seed13}
\end{figure*}

\subsection{\texorpdfstring{A logical qutrit at thirteen parties}{A logical qutrit at thirteen parties}}

At thirteen parties the rank-three ternary seed plays two roles. We first use it directly
to make a pure state. We then show how a logical qutrit can be coupled to a
second code to build seeds of composite dimension.
Let $\ket{\bar\mu}_T$, $\mu=0,1,2$, be an orthonormal basis of its support. For an AME$(14,q)$ parent $\Phi_q$,
choose three computational basis labels and put
$\ket{\bar\mu}_{Q_q}=\sqrt q\,{}_0\!\bra\mu\Phi_q\rangle$.
The full set of $q$ projected branches spans a code that corrects any six erasures.
For a stabilizer parent it is a pure $[[13,1,7]]_q$ code.
Theorem~\ref{thm:coupling} gives the state
\begin{equation}
\ket{\Psi_q}=\frac1{\sqrt3}\sum_{\mu=0}^{2}\ket{\bar\mu}_{T}\otimes\ket{\bar\mu}_{Q_q},
\label{eq:bellpair}
\end{equation}
a maximally entangled pair between the logical qutrit of the seed code $T$ and three logical levels of $Q_q$,
with output party $j$ holding seed qutrit $j$ and surviving parent party $j$. The reference party $0$ is consumed by the projection.
For $q\geq13$ the parent may be taken as the equal superposition of a
Reed--Solomon $[14,7,8]_q$ code, and the second factor becomes an equal superposition over a coset of a
$[13,6,8]_q$ generalized Reed--Solomon code.
An explicit polynomial sum is given in Appendix~\ref{app:seeds}.
The cases $q=5$, $7$ and $8$ give AME$(13,15)$, AME$(13,21)$ and AME$(13,24)$.
No construction of AME$(13,15)$, AME$(13,21)$ or AME$(13,24)$ was previously known.

\subsection{\texorpdfstring{Correlating logical registers at thirteen parties}{Correlating logical registers at thirteen parties}}
\label{sec:composite13}
At thirteen parties the product of a rank-$16$ qubit seed and the rank-three ternary
seed would require $48$ parent branches. To obtain AME$(13,66)$ from an AME$(14,11)$
parent, we have only eleven. We keep the two code spaces and change the state of
their logical registers (Fig.~\ref{fig:seed13}).

There are two steps. First choose a low-rank joint state whose logical marginals
are maximally mixed. Each physical factor then has the same reductions as its
original seed. We must still check whether the new correlations can be detected
on any six parties.

For this check, expand the reduction on a six-party set $A$ in products of Pauli
operators. A Pauli that fails to commute with a stabilizer generator maps the code
to an orthogonal space. Every other Pauli acts on the code as a logical Pauli up
to phase. Since every nonidentity stabilizer has weight at least seven, the only
remaining test concerns pairs of nontrivial logical Paulis. Their joint expectation
must vanish whenever both have representatives supported in $A$. The two supports
may occupy different subsets of $A$ (Appendix~\ref{app:seeds}).
\emph{Six levels.}
Write the binary logical basis as $|\ell,a,b,k\rangle$ with four binary
indices labelling the eigenvalues of four commuting logical $Z$ operators, and the ternary logical basis as $|t\rangle$. Let $V$ have columns
$(1,-1,0)^{\mathsf T}/\sqrt{2}$ and $(1,1,-2)^{\mathsf T}/\sqrt{6}$,
and put $D_{ab}=\mathrm{diag}((-1)^a,(-1)^b,(-1)^{a+b})$. Set
\[
 |s_{abk}\rangle=\frac{1}{\sqrt{2}}\sum_{t=0}^2\sum_{\ell=0}^1
 (D_{ab}V)_{t\ell}|\ell,a,b,k\rangle|t\rangle .
\]
These eight vectors are orthonormal. Their equal mixture $\rho$ has binary
logical marginal $\Id_{16}/16$ since $V^\dagger V=\Id_2$. The ternary marginal
is $\Id_3/3$ since averaging $D_{ab}VV^\dagger D_{ab}$ removes all
off-diagonal entries and the diagonal of $VV^\dagger$ is constant.

The mixture is diagonal in $a,b$ and proportional to the identity on $k$.
The binary Pauli labels in its expansion therefore lie in the span of the stabilizer generators,
logical $X,Z$ on $\ell$ and logical $Z$ on each of $a,b$.
Exactly 120 of the 1716 sets of six parties support a nontrivial ternary logical Pauli.
With the permutation in Appendix~\ref{app:seeds}, none of these sets supports a nonidentity
Pauli in the indicated binary span. For a nonidentity Pauli supported on at most six parties of just one factor,
the expectation vanishes because the logical marginals are maximally mixed.
This proves six-uniformity. Pairing the eight vectors with eight
orthonormal branches of an AME$(14,11)$ parent gives AME$(13,66)$.

In this example we had to control which binary Pauli labels occur in the
joint state. For twelve levels we can choose the two codes so that no six-party set
can detect a nontrivial logical operator from each code. This leaves us free to
choose any joint state with the required logical marginals.

\emph{Twelve levels.}
The ternary and four-level seeds have ranks three and four, so their product has rank
twelve. We reduce it to two. The four-level code encodes one logical ququart. For this code, 80 sets of six parties support a nontrivial logical Pauli.
We compare these sets with the 120 sets for the ternary code.
After permuting the four-level sites as in Appendix~\ref{app:seeds}, the two families are disjoint. It therefore suffices
to obtain maximally mixed logical marginals in dimensions three and four. Take
\begin{align*}
 \sqrt6 |v_0\rangle &= \sqrt3|0,0\rangle+\sqrt2|1,1\rangle+|2,2\rangle,\\
 \sqrt6 |v_1\rangle &= |0,1\rangle+\sqrt2|1,2\rangle+\sqrt3|2,3\rangle .
\end{align*}
Their equal mixture has rank two and marginals $\Id_3/3$ and $\Id_4/4$.
Pairing the two branches with an AME$(14,5)$ parent gives AME$(13,60)$.

\subsection{\texorpdfstring{From individual seeds to ranges of dimensions}{From individual seeds to ranges of dimensions}}

Write $d=rq$ and group the prime-power factors for which we have parents into $q$.
Tensoring the parents supplies an AME$(N+1,q)$ state. For the residual dimension
$r$, a seed of rank $R$ suffices as soon as $q\geq R$, or equivalently $d\geq rR$.
When $r=1$ we project one party of the parent.

\emph{Eleven parties.} Coupling the rank-three ternary and six-level seeds to a parent
gives AME$(11,3q)$ and AME$(11,6q)$ for odd prime powers $q\geq5$ and for $q=8$.
Multiplication by four extends both families to every power of two $q\geq8$,
starting from $24$ and $48$. The rank-two qubit seed and products of the pure states
cover the remaining dimensions $d\geq7$ except $12$. Section~\ref{sec:thirty} gives AME$(11,12)$.

\emph{Thirteen parties.} The residual dimensions are $1,2,3,4,6,12$.
For the rank-$16$ qubit seed of Ref.~\cite{coupled} we have $rR=32$.
The largest value among all six choices is $6\cdot8=48$. Thus the six-level seed sets the
threshold in this argument even though the qubit seed has higher rank.
Checking $43$ through $47$ separately gives every $d\geq43$.
Table~\ref{tab:new} lists the individual families.

\emph{Fifteen and seventeen parties.} At fifteen parties the rank-nine ternary
seed gives AME$(15,3q)$ for every prime power $q\geq9$. Four and five translates of
AME$(15,7)$ give AME$(15,28)$ and AME$(15,35)$, respectively.
The second construction also gives AME$(15,140)$ by attaching
a four-dimensional logical system. Two weighted sums give AME$(15,420)$ and AME$(15,840)$. At seventeen parties, weighted qubit and qutrit projectors give
ranks $216$ and $128$ at six and twelve levels, respectively. At both party numbers
we also keep track of the ranks obtainable by taking products and applying
Theorem~\ref{thm:coupling} repeatedly. This gives every $d\geq211$ at fifteen
parties and every $d\geq1525$ at seventeen. Appendix~\ref{app:coverage} gives
the finite checks for all four ranges.

These thresholds are sufficient. For fixed $N$, Keevash's partite decomposition
theorem~\cite[Theorem~1.7]{keevash} already gives an orthogonal array
OA$(d^k,N,d,k)$ of index one for every sufficiently large $d$. Its equal
superposition is AME$(N,d)$~\cite[Theorem~2]{helwigcui}. The seed ranks let
us give explicit numerical thresholds.

\begin{table}[!tb]
\caption{Consequences of the constructions. Here $q$ is a prime power and $(r,R)$ the local dimension and rank of
the seed. The integer-coverage rows combine pure states, parents, seeds and products.
 The last row is obtained by mixed-phase cancellation
(Sec.~\ref{sec:mixed}).
}
\label{tab:new}
\begin{ruledtabular}
\begin{tabular}{rll}
$N$ & local dimension & seed $(r,R)$\\
\hline
11 & $3q,6q$, $q\geq5$ & $(3,3),(6,3)$ and products\\
11 & every $d\geq7$ & all\\
13 & $3q$, $q\geq5$ & $(3,3)$\\
13 & $4q$, $q\geq5$ & $(4,4)$\\
13 & $6q$, $q\geq8$ & $(6,8)$\\
13 & $12q$, $q\geq5$ & $(12,2)$\\
13 & every $d\geq43$ & all\\
15 & $3q$, $q\geq9$ & $(3,9)$\\
15 & every $d\geq211$ & all\\
17 & every $d\geq1525$ & all\\
\hline
13 & $26$ & mixed phase\\
\end{tabular}
\end{ruledtabular}
\end{table}

\section{\texorpdfstring{Cancellation in the sum over phases}{Cancellation in the sum over phases}}
\label{sec:mixed}

Consider a dimension left uncovered by the preceding calculation, $26=2\cdot13$.
At thirteen parties the available rank-$16$ qubit seed needs more than the thirteen
branches of an AME$(14,13)$ parent.
In Fig.~\ref{fig:picture}(c), several nonzero contributions to the same matrix entry sum to zero.

\subsection{The phase form}

Let the small factor be a qubit, $r=2$, and let $q$ be an odd prime power. Each party holds a binary digit $x_i$
and a digit $y_i\in\F_q$. Following Kitamura~\cite{kitamura96}, give every basis state an amplitude of the same
modulus, with a sign and a $q$-level phase,
\begin{gather}
 \psi(x,y)=(2q)^{-N/2}(-1)^{f_G(x)}\,\chi\big(f_\Gamma(x,y)\big),
 \label{eq:ansatz}\\
 \Gamma=\begin{pmatrix}H&B\\B^{\mathsf T}&C\end{pmatrix}.\nonumber
\end{gather}
Here $\chi(z)=e^{2\pi i\Tr_{\F_q/\F_p}(z)/p}$ is the standard additive character of $\F_q$, equal to
$e^{2\pi iz/p}$ when $q=p$ is prime. For a symmetric matrix $M$ with zero diagonal, $f_M(v)=\sum_{i<j}M_{ij}v_iv_j$
contributes one term for each pair of entries of $v$. The matrix $G$ over $\F_2$ pairs binary digits in the sign.
The $2N\times2N$ matrix $\Gamma$ over $\F_q$ acts on all digits $(x,y)$, with the binary digits read as the
elements $0,1$ of $\F_q$. Its blocks come from three $N\times N$ matrices: $H$ and $C$, symmetric with zero
diagonal, pair binary digits and $q$-level digits, respectively, while $B$ is arbitrary and ties the binary digit
of one party to the $q$-level digit of another. Splitting the sum by blocks gives
$f_\Gamma(x,y)=f_H(x)+x^{\mathsf T}By+f_C(y)$.

Read as Eq.~\eqref{eq:branches}, the state is a superposition of $2^N$ branches, one for each binary string $x$.
The branch $x$ pairs the basis state $\ket x$, weighted by its sign, with the $q$-level graph state of $C$
multiplied by the $x$-dependent phases $\chi(x^{\mathsf T}By)$. The matrix $B$ determines these phases and hence
which off-diagonal branch blocks vanish on a given cut.

\subsection{How a coherence cancels}

Retain a balanced set $A$ of $k$ parties and trace its complement $T$. An off-diagonal entry of $\rho_A$ compares
two retained labels $(x_A,y_A)$ and $(x'_A,y'_A)$. Write $\beta=x_A-x'_A\in\{0,\pm1\}^A$ for the signed binary
difference and $\delta=y_A-y'_A\in\F_q^A$. The entry is a sum over the traced digits, and the sum splits into two
steps (Fig.~\ref{fig:picture}c).

\emph{The $q$-level sum.} Summing $\chi$ over the traced $q$-level digits gives zero unless a linear equation
holds,
\begin{equation}
 C_{TA}\,\delta=-B_{AT}^{\mathsf T}\,\beta,
 \label{eq:linear}
\end{equation}
where subscripts select rows and columns. If Eq.~\eqref{eq:linear} has no solution, the entry vanishes.

\emph{The binary sum.} If Eq.~\eqref{eq:linear} is soluble, the remaining sum over the traced binary digits
factorizes into one term per traced party,
\begin{equation}
 \prod_{j\in T}\big(1+(-1)^{\sigma_j}\chi(c_j)\big),
 \label{eq:product}
\end{equation}
with $\sigma=G_{TA}|\beta|\bmod2$ and $c=H_{TA}\beta+B_{TA}\delta$. A factor vanishes exactly when $\sigma_j=1$ and
$\Tr_{\F_q/\F_p}(c_j)=0$, which for a prime field means $c_j=0$.
\begin{definition}\label{def:vanishing}
A traced party $j$ gives the entry a vanishing factor if
\begin{equation*}
 \sigma_j=1\quad\text{and}\quad\Tr_{\F_q/\F_p}(c_j)=0 .
\end{equation*}
\end{definition}
For fixed values of the other traced binary digits, the two values of $x_j$ give opposite contributions to the
selected matrix entry. Summing over $x_j$ therefore sets that entry to zero.

If $\beta=0$, the binary sum cannot vanish, so Eq.~\eqref{eq:linear} must force $\delta=0$. This means that every
$C_{TA}$ has full column rank, so that the $q$-level graph state of $C$ is itself AME~\cite{helwig2013}. For
$\beta\neq0$ there is then at most one soluble $\delta$.
\begin{proposition}\label{prop:cut}
The state~\eqref{eq:ansatz} is AME if and only if every $C_{TA}$ has full column rank, and on every balanced cut
every nonzero $\beta$ for which Eq.~\eqref{eq:linear} is soluble has a vanishing factor.
\end{proposition}
This criterion expresses the cancellation used in Kitamura's Lean certificate for AME$(9,6)$~\cite{kitamura96},
whose phase structure is also described in Refs.~\cite{hzlatin,coupled}. The two-step summation above proves it
over any odd finite field. It
reduces AME to finitely many exact conditions. A randomized search that anneals $C$, chooses $G$ and solves for
$B$ and $H$, without starting from a known state, produces states satisfying Proposition~\ref{prop:cut} at
$(N,2q)=(7,6)$, $(9,6)$, $(7,10)$, $(9,10)$, $(11,10)$ and $(7,18)$, the last over
$\F_9$~\cite{repo}. These dimensions were already known to admit AME states. The examples show that the method
is not tied to six levels.

\subsection{The coupled construction inside the phase form}

To see which restriction we must relax for dimension $26$, first recover the
parent prescription within the phase formula. In this special case a single field
element labels the parent branch for every cut.
Take a parent graph over $\F_q$ on $N+1$ vertices whose graph state is AME, let $C$ be its restriction to the
physical vertices and $\tau$ the row of the reference vertex, and put $B=\alpha\tau^{\mathsf T}$ for a vector
$\alpha\in\F_q^N$ and $H=0$.
For each occupied label $\alpha\cdot x$, sum the signed binary basis vectors with that label coherently.
The normalized sums are orthogonal. Their mixture, weighted by the fraction of strings with each label, is the
candidate seed of Sec.~\ref{sec:coupling}.
For different reference labels, the partial traces between the parent branches vanish on every cut. For equal
labels, the parent supplies a diagonal block instead, and any remaining coherence must vanish through the binary
sum.
\begin{definition}\label{def:badword}
For $\eta\in\F_2^N$, the stabilizer element of the qubit graph state $\ket G$ is
\begin{equation*}
 S_\eta=\prod_{i=1}^N\Big(X_i\prod_{j=1}^N Z_j^{G_{ij}}\Big)^{\eta_i}=(-1)^{f_G(\eta)}X^\eta Z^{G\eta}.
\end{equation*}
For $\eta\neq0$ its weight is $\operatorname{wt}(S_\eta)=|\operatorname{supp}(\eta)\cup\operatorname{supp}(G\eta)|$,
and $S_\eta$ is low-weight when $\operatorname{wt}(S_\eta)\leq k$.
\end{definition}
The stabilizer expansion $\ketbra GG=2^{-N}\sum_\eta S_\eta$ shows that $\ket G$ is $k$-uniform exactly when every
nonidentity stabilizer element has weight greater than $k$~\cite[Secs.~2.3 and 3.2]{helwig2013}.
\begin{proposition}\label{prop:tag}
With $B=\alpha\tau^{\mathsf T}$ and $H=0$, the state~\eqref{eq:ansatz} is AME if and only if, for every nonidentity
$S_\eta$ of weight at most $k$, every signed sum $\sum_{i\in I}\pm\alpha_i$ is nonzero, where
$I=\operatorname{supp}(\eta)\cap\operatorname{supp}(\alpha)$.
\end{proposition}
The proof is in Appendix~\ref{app:tag}. With the qubit graph of an existing eleven-qubit two-branch mixture and
$\alpha_i=1$ on five parties and zero elsewhere, every signed sum is $\pm1$ or $\pm3$. This gives AME$(11,2q)$ in the same phase form
for every odd prime power $q$ of characteristic at least five.

In this form the coupled construction is a special case: $B$ has rank one and the labels $\alpha\cdot x$ play the
role of branch indices.
The rank of the binary mixture equals the number of occupied labels, which is at most $q$.
At thirteen parties a $6$-uniform qubit mixture has rank at least
nine, a stabilizer one at least sixteen, and the explicit seed of Ref.~\cite{coupled} needs a parent with
$q\geq17$. The lower bound of nine leaves room for a nonstabilizer seed of rank at most thirteen, but none is
known. Here we instead use a $B$ of higher rank, which lets the $q$-level factor distinguish branches differently
on different cuts. Proposition~\ref{prop:cut} still applies.

\subsection{AME(13,26)}

\begin{figure}[!tb]
\centering
\begin{tikzpicture}[scale=1.5,font=\scriptsize]
 \foreach \a in {0,...,12}{
  \foreach \b in {0,...,12}{
   \ifnum\a<\b
    \pgfmathtruncatemacro{\dd}{mod(\b-\a,13)}
    \pgfmathtruncatemacro{\sq}{(\dd==1)||(\dd==3)||(\dd==4)||(\dd==9)||(\dd==10)||(\dd==12)}
    \ifnum\sq=1 \draw[gray!40] ({90-360*\a/13}:1) -- ({90-360*\b/13}:1);\fi
   \fi}}
 \foreach \a/\c in {0/0,1/1,2/0,3/1,4/1,5/0,6/0,7/0,8/0,9/1,10/1,11/0,12/1}{
   \ifnum\c=1
     \fill[qcol] ({90-360*\a/13}:1) circle (0.075);
   \else
     \filldraw[draw=rcol,fill=white,thick] ({90-360*\a/13}:1) circle (0.075);
   \fi
   \node at ({90-360*\a/13}:1.2) {$\a$};}
 \fill[qcol] (1.55,0.6) circle (0.075); \node[anchor=west] at (1.65,0.6) {$\cQ$: nonzero squares};
 \filldraw[draw=rcol,fill=white,thick] (1.55,0.3) circle (0.075); \node[anchor=west] at (1.65,0.3) {$\cN$: nonsquares and $0$};
 \node[anchor=west,align=left] at (1.45,-0.15) {sign: Paley graph (gray)};
 \node[anchor=west,align=left] at (1.45,-0.6) {$13$-level graph: $\cQ$--$\cN$,\\ weight $1/(a-b)$};
 \node[anchor=west,align=left] at (1.45,-1.05) {coupling $B$: Eq.~(\ref{eq:B})};
\end{tikzpicture}
\caption{The thirteen parties of the AME$(13,26)$ state, labelled by $\F_{13}$. Gray edges form the Paley graph,
which sets the binary signs. The $13$-level graph joins every nonzero square (filled) to every nonsquare or $0$
(open) with Cauchy weight $1/(a-b)$. The maps $a\mapsto ua+v$ with $u$ a nonzero square preserve the Paley graph,
and they organize the proof.}
\label{fig:ame1326}
\end{figure}
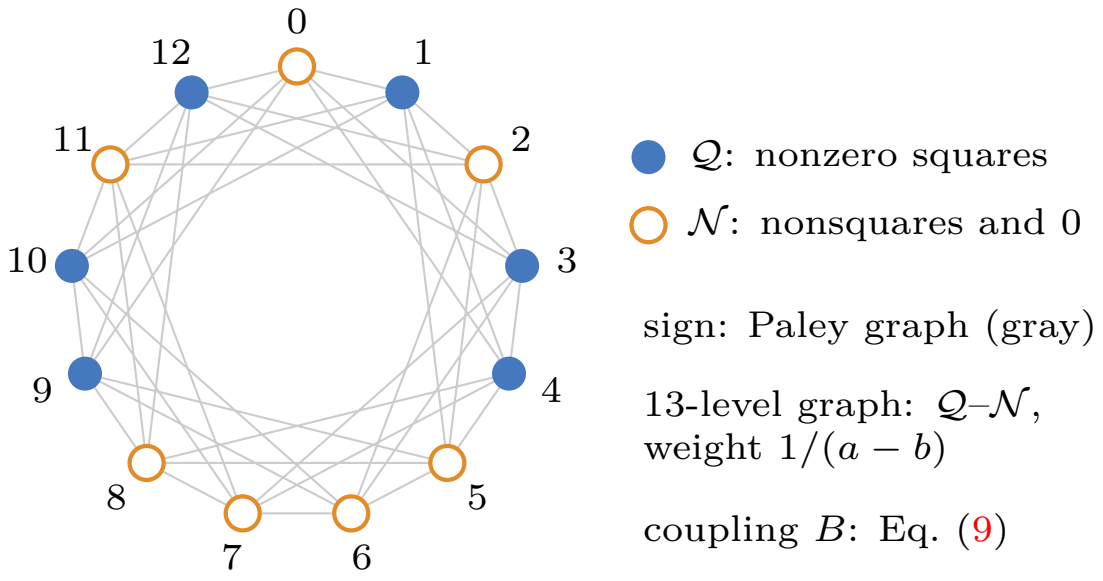

At $N=13$ and $q=13$ the search succeeds, and the solution has a closed form. Label the parties by the elements
of $\F_{13}$. Let $\cQ=\{1,3,4,9,10,12\}$ be the nonzero squares and $\cN=\F_{13}\setminus\cQ$ the nonsquares
together with $0$. Figure~\ref{fig:ame1326} shows the partition and the Paley graph.
\begin{itemize}
\item The sign is that of the Paley graph: $G_{ab}=1$ when $a-b$ is a nonzero square.
\item The $13$-level graph is bipartite between $\cQ$ and $\cN$, with Cauchy weights $C_{ab}=C_{ba}=1/(a-b)$ for
$a\in\cQ$, $b\in\cN$, and $C_{ab}=0$ inside each part.
\item The coupling $B$ vanishes on the columns in $\cQ$ and on the diagonal. For $b\in\cN$ and $a\neq b$,
\begin{equation}
 B_{ab}=\begin{cases}
 3b/(a-b)^2, & a\in\cQ,\\
 9/(a-b), & a\in\cN,\ a\neq0,\\
 8/(0-b), & a=0,
 \end{cases}
 \label{eq:B}
\end{equation}
and $H=0$.
\end{itemize}

\emph{Reduction to a scalar condition.} Fix a cut. Every square submatrix of a Cauchy matrix is invertible, so the
$13$-level graph is AME on its own, and the linear equation~\eqref{eq:linear} has a one-dimensional left kernel.
Because $B$ has no columns in $\cQ$, the right-hand side of Eq.~\eqref{eq:linear} vanishes on the traced parties
in $\cQ$. These rows of $C_{TA}$ form an invertible Cauchy block on the retained parties in $\cN$, so every
solution has $\delta=0$ there. The vector $c$ involves $\delta$ only through the columns of $B$, which lie in
$\cN$, so every $c_j$ vanishes. Every soluble entry with $\sigma\neq0$ is therefore cancelled. What remains are
binary differences with $G_{TA}|\beta|=0$, which are orthogonal to the Paley graph on this cut. For these
Eq.~\eqref{eq:linear} must be insoluble, a single scalar condition per cut and difference.

The Cauchy structure makes this scalar explicit. The left kernel of $C_{TA}$ is given by partial fractions, and
the rows of $B$ are built from its derivatives and residues, as derived in Appendix~\ref{app:hermite}. Put
$\epsilon_0=-1$ and $\epsilon_a=1$ for $a\neq0$. The confluent Cauchy, or Hermite, coupling defined there with row
weights $5\epsilon_a$ gives the rows of Eq.~\eqref{eq:B} in $\cN$, and in a row $a\in\cQ$ it gives
$3a/(a-b)^2$. Adding $10C_{a\cdot}$ to that row yields $3b/(a-b)^2$. This addition is a local controlled
translation of the $13$-level digit, a local unitary. A partial-fraction identity then reduces the scalar
condition to
\begin{equation}
 \sum_{i\in A}\epsilon_i\,\beta_i\,P_A'(a_i)\neq0,\qquad P_A(z)=\prod_{i\in A}(z-a_i).
 \label{eq:hermite}
\end{equation}
Here $P_A'(a_i)=\prod_{j\in A,j\neq i}(a_i-a_j)$, so each retained party contributes the product of its label
differences to the other retained parties. The same reduction holds over any odd finite field for $N=2k+1$
distinct labels split into $k$ and $k+1$ parties (Appendix~\ref{app:hermite}). Because $\beta$ ranges over all
signed vectors with a given support,
the signs $\epsilon_i$ can be absorbed into $\beta$. The split into $\cQ$ and $\cN$ no longer appears either.
What is left depends only on the binary graph and the labels.

\emph{Verification.} For the Paley graph there are $2496$ pairs $(A,\pm\beta)$ to check. The maps $a\mapsto ua+v$
with $u$ a nonzero square form a group of order $78$. They do not preserve $\cQ$ and $\cN$, but after the
reduction above they need not. They preserve the Paley graph, and they multiply each unweighted sum
$\sum_{i\in A}\beta_iP_A'(a_i)$ by the nonzero constant $u^{5}$. The $2496$ conditions fall into $32$ orbits of
size $78$, and all $32$ representative sums are nonzero (Appendix~\ref{app:orbits}). Hence the state is
AME$(13,26)$. Independently, an exact check of Proposition~\ref{prop:cut} on all $1716$ balanced cuts finds no
violation among $1\,249\,248$ signed conditions. Direct summation of individual coherences over all
$2^7\cdot13^7\approx8\times10^9$ traced configurations, using no reduction at all, confirms vanishing entries
exactly.

\emph{Smaller fields.} Dimension $26$ is not a prime power, no AME state of thirteen qubits exists, and the
published coupled-branch families at thirteen parties start at $q=17$~\cite{coupled}. The state was found by
imposing the order-six symmetry of multiplication by squares and searching exhaustively, and the Hermite form was
then recognized in the solution. The bipartite reduction requires a $6\times7$ matrix all of whose square
submatrices are invertible, that is, a $[13,6]$ MDS code over $\F_q$. For $q=5$ and $9$, shorten the code to $[12,5]$ and $[11,4]$, respectively. These codes and the original $[13,6]$ code for $q=7$ and $11$ all exceed the MDS length bound $q+1$~\cite{ball,balldebeule}.
This excludes those four fields within the bipartite reduction. A mixed-phase state with a different $q$-level graph is not excluded.

\section{\texorpdfstring{Changes that preserve the cancellation}{Changes that preserve the cancellation}}
\label{sec:freedom}

If every cross term vanishes separately, changing the phase of any branch
preserves the AME condition. In a mixed-phase state, changing one phase can
disturb a cancellation between several terms. Even when a change preserves
the reductions, it may amount to a local change of basis.

We identify states related by local unitaries and permutations of the parties.
Infinitely many inequivalent AME$(4,6)$ states are known, including real
ones~\cite{rather23,pandya46,bruzdageomagic}. We study seven and nine
six-level parties, where we can compare explicit phase variations with the
linearized AME equations on the full state space. We first need a way to
distinguish the states along a proposed curve.

\emph{Inequivalent states.} The randomized search of Sec.~\ref{sec:mixed} over $\F_3$ produced $213$ nine-party
states in $220$ runs, each run stopping after ten binary graphs, and $500$ seven-party states in $500$ runs. To
compare them we use an invariant that AME does not fix. Choose one party $s$ and partition the remaining parties into two
sets $L,E$ of size $k$. Trace out $E$ and realign~\cite{chenwu2003} the remaining matrix $\rho_{sL}$ into a matrix $X$ that maps
the pair of indices of $s$ to the pair of indices of $L$. Then
\begin{equation}
 J(s,L,E)=6^{2k}\Tr\big[(XX^\dagger)^2\big]
 \label{eq:J}
\end{equation}
is unchanged by local unitaries, because those on $E$ drop out in the trace and those on $s$ and $L$ multiply $X$
by unitaries on its two sides. It belongs to the invariants built from partial transposition and
realignment~\cite{bhosale2013,rather23,ramadas}. Its mean $\bar J$ over all partitions is also invariant under
party permutations. For Eq.~\eqref{eq:ansatz}, quadratic elimination, Gauss sums and enumeration of the remaining
binary variables give $\bar J$ exactly as a rational number. The $213$ nine-party states have $212$ distinct
means, and the one coinciding pair is equivalent. The same computation gives $\bar J=153/1792$ for Kitamura's
state, which differs from all $213$. Among the first hundred seven-party states the exact $J$ multisets
distinguish at least $99$ classes, and a numerical comparison separates all of them from the state of Shi et
al.~\cite{shi7}.

\emph{Continuous families.} The simplest motion acts on two qubit digits, $\psi_t=e^{itZ_iZ_j}\psi$ with
$Z_i=(-1)^{x_i}$. It keeps all amplitude moduli, and for any tensor product $V$ of local Hermitian involutions a
short calculation gives
\begin{equation}
 \rho_A(e^{itV}\psi)=\frac{\Id}{6^k}+i\sin t\cos t\,[V_A,M_A],
 \label{eq:integration}
\end{equation}
where $V=V_A\otimes V_T$ and $M_A=\Tr_T[(\Id\otimes V_T)\ketbra\psi\psi]$. If the first derivative vanishes on
every cut, the whole curve is AME. In terms of Proposition~\ref{prop:cut}, consider a cut with $i$ retained and
$j$ traced. The derivative matters only when the retained binary label changes at $i$, and then it flips the
binary sign at $j$. Cancellation fails precisely when the factor associated with $j$ is the only vanishing factor of that entry. The
phase variation $e^{itZ_iZ_j}$ preserves AME for every $t$ if this never occurs on any balanced cut separating $i$
and $j$, in either orientation. For several such pairs, their angles can be varied independently if and only if
toggling any subset of the corresponding edges in $G$ gives an AME state. After removing phases confined to one side of the cut, each coherence is a Laurent polynomial in the
variables $z_e=e^{4it_e}$, of degree at most one in each after multiplying by a monomial, so its values at the
corners $z_e=\pm1$ decide it everywhere.

A direction is essential when it is independent of the tangent space of the local-unitary orbit. Three of the $213$
nine-party states admit such a two-party phase curve with an essential tangent direction. Along each curve $\bar J(t)$ is a nonconstant
trigonometric polynomial, so each curve contains uncountably many inequivalent states. Two of the three curves are
the same family, related by an explicit local unitary at every angle, and the third is distinct from both at
every angle. Most sampled seven-party states admit essential exact curves of this kind. Phase curves
$e^{itZ_S}\psi$, with $Z_S$ a product of several $Z_i$, preserve the amplitude moduli, while real-amplitude curves
$(\cos t\,\Id+\sin t\,Z_S)\psi$ change them. The state of Shi et al.\ consists of sixteen branches whose cross
terms vanish on every cut, so all sixteen branch phases are free, and eight of them are essential.

\emph{Isolated states.} To look for motion beyond phases, we replace the binary factor of Eq.~\eqref{eq:ansatz} by
arbitrary normalized complex amplitudes $\gamma_x$, keeping $C$ and $B$ fixed. Kitamura's state and the other
$210$ nine-party states have no essential tangent direction in this larger set. To exclude motions outside it, we
linearized the AME conditions on the full space of nine-party states. At all $211$ states the kernel has real
dimension $316$, exactly the dimension of the local-unitary orbit. The upper bound comes from exact ranks over
finite fields (Appendix~\ref{app:rank}), and the local-unitary directions give the matching lower bound. On a
slice transverse to the orbit the linearized conditions are then injective, so every AME$(9,6)$ state close enough
to one of these states is obtained from it by local unitaries. At the base points of the two families the kernel
has exactly one further dimension, the known curve. This is the analogue of the defect of a unitary matrix with
fixed moduli~\cite{tadej2008defect}, and of first-order deformation tests for AME$(4,6)$
states~\cite{pandya46}. A seven-party state with no essential direction in the larger set has, by contrast, a
full kernel of dimension $930$ by the same finite-field method, of which $246$ come from local unitaries. Newton
iterations along the extra directions converge to nearby numerical solutions with different values of $J$, but no
exact family through this state has been certified.

\section{Discussion}
\label{sec:outlook}
In the parent construction, reducing the seed rank expands the range of usable
parents. At thirteen parties the six-level seed needs eight branches in place of
$48$, and the twelve-level seed needs two in place of twelve.
The ternary seed reaches its lower bound of three. The minimum rank of a six-uniform mixture on thirteen six-level parties remains unknown.

An AME$(14,7)$ parent supplies seven branches. A seed of rank at most seven would therefore give AME$(13,42)$.

In AME$(13,26)$ the two factors cancel cross terms jointly in the partial trace, without a seed of sufficiently small rank. Such joint cancellation is of particular interest for even $N$, since at most one
branch can satisfy the parent conditions on every balanced cut.

For nine six-level parties the mixed-phase construction yields both continuous
families and locally isolated states. The latter conclusion required testing
perturbations of all amplitudes, since restricting the phases alone could
miss a deformation outside the construction.

\section*{Data availability}
Appendix~\ref{app:seeds} gives the generators and site permutations for the composite seeds
of Sec.~\ref{sec:composite13}. The supplementary data include the matrices, logical states
and exact checks for the eleven-, fifteen- and seventeen-party constructions in Appendix~\ref{app:coverage}. They are in the folder \texttt{supplement} of the companion repository~\cite{repo}, together with the script that runs the supplementary checks.
The companion repository~\cite{repo} contains the outputs of the randomized phase search,
the verification of AME$(13,26)$ and the code and data for Sec.~\ref{sec:freedom}.

\begin{acknowledgments}
This work was supported by the QuantERA II Programme (VERIqTAS project), which has received funding from the
European Union's Horizon 2020 research and innovation programme under Grant Agreement No. 101017733. We also
acknowledge funding from the European Union's Horizon Europe research and innovation programme under Grant
Agreement No. 101080086 (NeQST). We acknowledge ACK Cyfronet AGH (Poland) for awarding this project access to
the LUMI supercomputer, owned by the EuroHPC Joint Undertaking, hosted by CSC (Finland) and the LUMI consortium
through the PLGrid infrastructure, grant PLL/2026/020355.
\end{acknowledgments}

\section*{AI use statement}
The author used the AI assistants Claude (Anthropic) and Codex (OpenAI) to write and test the code in the companion
repository, run and cross-check the computations, search the literature, and draft and edit the text. The author
checked the results and the text and takes full responsibility for the content of this article.

\appendix
\section{Parent states}
\label{app:parents}

\begin{table}[!tb]
\caption{The AME$(L,q)$ parents used in the coupling. Here $q$ is a prime power and $L=N+1$ the number of parent
parties.}
\label{tab:parents}
\begin{ruledtabular}
\begin{tabular}{rll}
$L$ & $q$ & source\\
\hline
12, 14 & odd $q\geq7$ & Ref.~\cite[Theorem~1]{hz}\\
16, 18 & odd $q\geq9$ & Ref.~\cite[Theorem~1]{hz}\\
12 & $5$ & Ref.~\cite[Theorem~2]{bb}\\
14 & $5$ & Ref.~\cite[Sec.~6]{ballqmds}\\
12, 14 & $8$ & Ref.~\cite[Sec.~VI~F]{grasslroetteler}\\
18 & $5,7$ & Code Tables~\cite{grasslodd}\\
18 & even $q\geq32$ & Reed--Solomon~\cite{helwigcui}\\
14, 16 & even $q\geq16$ & Reed--Solomon~\cite{helwigcui}\\
\end{tabular}
\end{ruledtabular}
\end{table}

Theorem~\ref{thm:coupling} needs an actual AME$(N+1,q)$ parent. Table~\ref{tab:parents} lists the parents used in
this paper and their sources. Tensor products of the listed parent states, grouping corresponding local subsystems into one
party, give parents whose local dimensions are the products of the constituent
dimensions~\cite[Lemma~2]{shi2021masking}. For the last two rows there is a direct argument. For even $L=2h\leq q+1$, an
extended Reed--Solomon $[L,h,h+1]_q$ code has every set of $h$ coordinates independent. In the equal superposition
of its codewords, each retained word on an $h$-set therefore occurs exactly once, and distinct codewords never
agree on the complementary $h$ coordinates, so every $h$-party reduction is maximally mixed~\cite{helwigcui}. The
eight-level parents are the stabilizer states of the Hermitian self-dual $[12,6,7]_{64}$ and $[14,7,8]_{64}$ codes
of Ref.~\cite{grasslroetteler}, whose nonidentity stabilizers act on at least seven and eight parties.

\section{Seed data}
\label{app:seeds}

\emph{Fifteen and seventeen parties.}
The supplementary data give $13$ independent commuting Pauli generators on fifteen qutrits and $14$ on seventeen.
Their restrictions to every eight- and nine-party complement, respectively, have full row rank over $\F_3$.
Thus only the identity survives the partial trace of the stabilizer sum. The normalized projectors
have ranks $3^{15-13}=9$ and $3^{17-14}=27$.

\emph{Rank-three ternary seed.} Let $\F_9=\F_3[i]$ with $i^2=-1$ and $\bar x=x^3$. Label the parties $0$ and
$(s,j)$ with $s\in\{A,B,C\}$, $j\in\mathbb Z_4$, ordered $0,A_0,\ldots,A_3,B_0,\ldots,C_3$. The map
$(\sigma x)_0=-i\,\bar x_0$, $(\sigma x)_{(s,j+1)}=\bar x_{(s,j)}$ has order four. With
\begin{align*}
v&=(1\,|\,1{+}i,-1,-1,0\,|\,0,-1,0,1{-}i\,|\,-1,0,0,0),\\
u&=(0\,|\,0,1,-1,1\,|\,1,0,-1,0\,|\,0,0,1{+}i,1{-}i),
\end{align*}
the code $C$ is the $\F_9$-span of $v,\sigma v,\sigma^2v,\sigma^3v,u,\sigma u$. It is Hermitian self-orthogonal with
minimum distance $7$ and weight distribution $(A_7,\ldots,A_{13})=(960,4680,19400,$ $64608,140256,186528,115008)$.
With $c_j=a_j+ib_j$ and $\omega_3=e^{2\pi i/3}$, the seed is
\begin{equation}
\rho_T=3^{-13}\sum_{c\in C}\,\bigotimes_{j}\omega_3^{\,2a_jb_j}X^{a_j}Z^{b_j},
\end{equation}
where $ZX=\omega_3XZ$. The phase makes $c\mapsto\bigotimes_j\omega_3^{2a_jb_j}X^{a_j}Z^{b_j}$ a homomorphism on $C$, so $\rho_T$ equals one third of the projector onto the code space. Every term with $c\neq0$ acts on at least seven
parties, so all six-party reductions are maximally mixed.

The unrestricted classical parameters $[13,6,7]_9$ were also known~\cite{grassl13linear}. The tabulated code comes from the extended quadratic-residue $[20,10,10]_9$ code by puncturing three and shortening four coordinates. All codes obtained this way have a different weight distribution, so they are not equivalent to $C$.

\emph{Polynomial form for $q\geq13$.} Choose distinct $\alpha_1,\ldots,\alpha_{13}\in\F_q$ and three distinct
$t_0,t_1,t_2\in\F_q$. Relabel the seed coordinates $1,\ldots,13$ in the order above. Taking the parent reference
at infinity, where evaluation means the coefficient of $x^6$, gives
\begin{equation}
\ket{\Psi_q}=\frac1{\sqrt3\,q^3}\sum_{\mu=0}^{2}\sum_{\deg g<6}
\ket{\bar\mu}_T\otimes\bigotimes_{j=1}^{13}\ket{t_\mu\alpha_j^6+g(\alpha_j)}.
\label{eq:rsT1}
\end{equation}
For each $\mu$ the inner sum has $q^6$ distinct words and is one coset of a $[13,6,8]_q$ Reed--Solomon code.
The seed branches are orthonormal, so the displayed coefficient normalizes the state. Theorem~\ref{thm:coupling}
proves six-uniformity, including at $q=13$.

\emph{Composite seeds.} We number the sites from $0$ to $12$.
For the ternary and four-level factors of Sec.~\ref{sec:composite13} we use
Hermitian self-orthogonal codes over $\F_9$ and $\F_{16}$, respectively.
The generator matrices are $[\Id_6\mid M]$. Each line below gives one row of each $M$.
\[
\begin{array}{cc}
\F_9 & \F_{16}\\
\mathtt{8318534} & \mathtt{0FDE7C7}\\
\mathtt{7482127} & \mathtt{99E15D7}\\
\mathtt{1153555} & \mathtt{AD9A982}\\
\mathtt{0718455} & \mathtt{AC88321}\\
\mathtt{5647770} & \mathtt{7699A39}\\
\mathtt{4881134} & \mathtt{EAD4A05}\\
\end{array}
\]
In the first column $a+3b$ denotes $a+ib$. In the second, each hexadecimal
digit represents a polynomial in $z$ modulo $z^4+z+1$, with the low bit giving
the constant term. For the four-level code write each entry as $a+bz$ over
$\F_4$ and use the Pauli label $(a,b)$. The Hermitian orthogonality argument
above gives commuting generators after taking the field trace to $\F_2$~\cite{ketkar2006}.
Any consistent choice of stabilizer phases suffices.

For the qubit code encode a Pauli label $(x,w)$ by the integer
$\sum_{j=0}^{12}2^j(x_j+2^{13}w_j)$ and use the Hermitian representative
$i^{x\cdot w}X^x Z^w$. The nine stabilizer generators are
\[
\begin{gathered}
1514497,51103234,30169092,60397832,\\
41491984,36799776,54579520,59577984,61038592 .
\end{gathered}
\]
The logical $X,Z$ on $\ell$ and the three logical $Z$ operators on $a,b,k$,
in that order, are
\[
 3444,33626,305490,568964,2809 .
\]
Choose $\ket{0,a,b,k}$ in the joint $+1$ eigenspace of the stabilizer
generators with logical $Z$ eigenvalues $1,(-1)^a,(-1)^b,(-1)^k$.
Apply the indicated logical $X$ to obtain $\ket{1,a,b,k}$.
For the ternary and four-level codes any orthonormal logical bases suffice.

For six levels, ternary site $j$ is paired with qubit site $\pi(j)$.
For twelve levels, four-level site $j$ is paired with ternary site $\eta(j)$.
In order of increasing $j$ the images are
\begin{align*}
\pi & = (1,9,2,10,12,0,3,11,6,4,5,8,7),\\
\eta & = (3,10,8,12,6,4,7,0,1,2,9,11,5).
\end{align*}
All three stabilizers have minimum nonzero weight at least seven.
The four-level code thus gives the six-uniform rank-four projector of Proposition~\ref{prop:seeds} after normalization.
To check the counts in Sec.~\ref{sec:composite13}, restrict each generator
matrix over $\F_9$ or $\F_{16}$ to the six columns of each set. Rank below
six is equivalent to a nonzero word of the Hermitian dual supported
there. For the binary test, enumerate the $2^{13}-1$ nonzero sums of the
nine stabilizer generators and the first four logical labels listed above.
None has support contained in the image under $\pi$ of any of the 120
ternary sets. Applying $\eta$ to the 80 four-level sets gives no intersection
with the family of 120 ternary sets.

\begin{table}[!tb]
\caption{Rank of $k$-uniform ternary mixtures of $N=2k+1$ parties. The lower bounds hold for arbitrary spectra.
The stabilizer bound is the first power of three not excluded by the projector program, or at $N=11$ by the
classification of additive codes. The last column is the
smallest rank constructed here.}
\label{tab:bounds}
\begin{ruledtabular}
\begin{tabular}{rrrr}
$N$ & lower bound & stabilizer bound & constructed\\
\hline
11 & 1 & 3 & 3\\
13 & 3 & 3 & 3\\
15 & 1 & 1 & 9\\
17 & 4 & 9 & 27\\
19 & 2 & 3 & --\\
21 & 8 & 9 & --\\
\end{tabular}
\end{ruledtabular}
\end{table}

\section{Lower bounds on the rank}
\label{app:lp}

We average marginal purities rather than the state, since averaging a state could change its rank. Let $p_l$ be
the average purity of the $l$-party reductions of an $N$-party mixture of local dimension $r$. For a $k$-uniform
mixture $p_l=r^{-l}$ for $l\leq k$, and the remaining purities are variables. From them we form the quantum weight
distributions and the shadow coefficients,
\begin{align}
 \mathsf A_j&=\binom Nj\sum_{l=0}^j(-1)^{j-l}\binom jl r^lp_l,\nonumber\\
 \mathsf B_j&=\binom Nj\sum_{l=0}^j(-1)^{j-l}\binom jl r^lp_{N-l},\nonumber\\
 \mathsf S_j&=\sum_{l=0}^N\binom Nl p_l\,[z^j](1-z)^l(1+z)^{N-l}.
\end{align}
$\mathsf A$ and $\mathsf B$ are related by the MacWilliams identity, and $\mathsf S$ comes from the positive
two-copy projectors onto the symmetric and antisymmetric local subspaces. All three are
nonnegative~\cite{rains,shadowbounds}. A rank of at most $R$ adds the linear conditions
\begin{equation}
 \mathsf A_j\leq R\,\mathsf B_j,\quad p_l/R\leq p_{N-l}\leq Rp_l,\quad p_l/r\leq p_{l+1}\leq rp_l,
\end{equation}
and $0\leq p_l\leq1$. In particular $\mathsf B_0=p_N\geq1/R$. The first follows from the Cauchy--Schwarz
inequality on the support of $\rho$, summed over errors of fixed weight. The second follows by purifying with a
reference of dimension at most $R$, and the third from the same argument for one party. No flat spectrum is
assumed. For a normalized projector one may add $p_N=1/R$, and this projector program gives the stabilizer column
of Table~\ref{tab:bounds} except at $N=11$. There the program allows rank one, and the stabilizer bound $3$ comes
instead from the classification of additive codes, which excludes a pure eleven-qutrit stabilizer
state~\cite[Sec.~VI]{danielsen}.

As an example we prove $R\geq3$ at $N=13$, $r=3$. Assume $R\leq2$. Each quantity in the first column below is
nonnegative, where $C_1=2p_{12}-p_1$ and $D_8=3p_8-p_9$ are instances of the second and third conditions. The
second column is a positive multiplier.
\begin{verbatim}
LP 8
B1 48/50531
B3 4/42757
B4 7/427570
B5 7/256542
S12 81/15548
S13 81/15548
C1 51/7774
D8 486/299
CONSTANT -1/23322
\end{verbatim}
After substituting $p_l=3^{-l}$ for $l\leq6$, the weighted sum has zero coefficient for each of
$p_7,\ldots,p_{13}$ and equals $-1/23322$. A sum of nonnegative terms cannot be negative, so $R\leq2$ is impossible.

\section{The AME(11,30) state}
\label{app:thirty}

The state is specified by the record in the file \texttt{data/paper/ame\_11\_30.txt} of the companion
repository~\cite{repo}. After the header come the eleven rows of the binary graph $G_2$, its reference label
$\ell$, the eleven rows of the ternary graph $G_3$, the phase vector $\theta$, the eleven rows of the five-level
graph $C$ and its reference label $\tau$. Indices start at zero.
With $\omega_n=e^{2\pi i/n}$, $a\in\F_2$ and $b\in\F_3$, the branches are
\begin{align}
 u_a(x)&=2^{-11/2}(-1)^{f_{G_2}(x)+a\,\ell\cdot x},\nonumber\\
 w_{a,b}(t)&=3^{-11/2}\omega_3^{\,f_{G_3}(t)+(a\theta+be_0)\cdot t},\nonumber\\
 v_b(y)&=5^{-11/2}\omega_5^{\,f_C(y)+b\,\tau\cdot y}.
\end{align}
Each party groups its digits $(x_i,t_i,y_i)$ into the $30$-level label $5(3x_i+t_i)+y_i$, and the state is
$6^{-1/2}\sum_{a,b}u_a\otimes w_{a,b}\otimes v_b$.

The cuts on which the binary off-diagonal block survives have a short description. For a retained five-set $A$ with
complement $T$, the qubit off-diagonal block is nonzero exactly when $\ell_T$ lies in the binary column space of
$G_{2,TA}$. This happens on $129$ cuts. On each of them $\theta_T$ lies outside the column space of $G_{3,TA}$ over
$\F_3$, so the qutrit off-diagonal block vanishes. The qutrit off-diagonal block vanishes on $443$ cuts in all, $314$ of them
shared with the $333$ cuts where the qubit block vanishes. The five-level graph augmented by $\tau$ has full rank
on all $924$ balanced cuts of twelve parties, so it is an AME$(12,5)$ parent.

\section{Proof of Proposition~\ref{prop:tag}}
\label{app:tag}

Fix a cut $(A,T)$ and a signed binary difference $\beta$ on $A$. With $B=\alpha\tau^{\mathsf T}$,
Eq.~\eqref{eq:linear} reads
\begin{equation}
 C_{TA}\delta=-\tau_T\,(\alpha\cdot\beta).
\end{equation}
The square matrix $[C_{TA}\mid\tau_T]$ is the matrix of a balanced cut of the parent, so it is invertible.
Equation~\eqref{eq:linear} is therefore soluble exactly when $\alpha\cdot\beta=0$, and then its unique solution
is $\delta=0$. With $H=0$ this gives $c=0$, so every traced party with $\sigma_j=1$ gives a vanishing factor. Hence the entry
vanishes unless $\alpha\cdot\beta=0$ and $\sigma=G_{TA}|\beta|=0$.

Put $\eta=|\beta|$, extended by zero outside $A$. The condition $G_{TA}\eta=0$ implies
$\operatorname{supp}(S_\eta)=\operatorname{supp}(\eta)\cup\operatorname{supp}(G\eta)\subseteq A$, so $S_\eta$ has
weight at most $k$. Conversely, if a nonidentity $S_\eta$ has weight at most $k$, choose a $k$-set $A$ containing
its support. Then $G_{TA}\eta=0$, and every choice of signs on $\operatorname{supp}(\eta)$ gives a difference
$\beta$ of two binary strings with $|\beta|=\eta$. The state is therefore AME exactly when $\alpha\cdot\beta\neq0$
for every such $\eta$ and every such $\beta$. Since this sum involves only
$I=\operatorname{supp}(\eta)\cap\operatorname{supp}(\alpha)$, this is the stated condition. If $I$ is empty the
sum is zero and the state is not AME. The argument uses only the absolute-trace character, so it holds over
extension fields as well.

For the eleven-party example in the main text, the binary graph and the five parties with $\alpha_i=1$ are
given in the file \texttt{data/paper/parent\_label\_example.txt} of the companion repository~\cite{repo}. It has $66$ nonidentity stabilizer elements $S_\eta$ of weight at most five. The sets
$\operatorname{supp}(\eta)$ intersect the five parties with $\alpha_i=1$ in exactly the five singletons and the ten
triples, so the signed sums are $\pm1$ and $\pm3$. These are nonzero in
characteristic at least five. The same equal choice fails in characteristic three, which does not rule out other
choices there.

\section{The Hermite coupling}
\label{app:hermite}

Take $N=2k+1$ distinct labels $a_i$ in an odd finite field, split into sets $\cQ$ and $\cN$ of sizes $k$ and
$k+1$, and write $P_S(z)=\prod_{i\in S}(z-a_i)$ for a set $S$ of parties. The $q$-level graph is the bipartite
Cauchy graph, $C_{ij}=C_{ji}=1/(a_i-a_j)$ for $i\in\cQ$, $j\in\cN$, and zero inside each part. For row weights
$\varsigma_i$ the Hermite coupling is
\begin{equation}
 B_{ij}=\begin{cases}
 -\varsigma_iP_{\cN}(a_i)/(a_i-a_j)^2, & i\in\cQ,\ j\in\cN,\\
 \varsigma_iP_{\cN}'(a_i)/(a_i-a_j), & i,j\in\cN,\ i\neq j,\\
 0, & \text{otherwise},
 \end{cases}
\end{equation}
with $H=0$. Its first case is a confluent Cauchy entry, the derivative of $1/(a_i-z)$ at $z=a_j$, which is the
reason for the name.

Fix a cut $(A,T)$. The block of $C_{TA}$ with rows $T\cap\cQ$ and columns $A\cap\cN$ is a square Cauchy matrix and
hence invertible. The columns of $B$ in $\cQ$ vanish, so the right-hand side of Eq.~\eqref{eq:linear} vanishes on
the rows $T\cap\cQ$, and every solution has $\delta=0$ on $A\cap\cN$. Then $B_{TA}\delta=0$, so $c=0$, and every
traced party with $\sigma_j=1$ gives a vanishing factor. Only binary differences with $G_{TA}|\beta|=0$ remain, and for these
Eq.~\eqref{eq:linear} must be insoluble.

The left kernel of $C_{TA}$ is one-dimensional. It vanishes on $T\cap\cQ$, and on $T\cap\cN$ it is given by
partial fractions,
\begin{equation}
 \xi_j=\frac{P_{A\cap\cQ}(a_j)}{P_{T\cap\cN}'(a_j)},\qquad
 \sum_{j\in T\cap\cN}\frac{\xi_j}{z-a_j}=\frac{P_{A\cap\cQ}(z)}{P_{T\cap\cN}(z)}.
\end{equation}
Equation~\eqref{eq:linear} is soluble exactly when $\xi$ annihilates its right-hand side, that is, when
$\sum_{i\in A}\beta_i\sum_{j\in T\cap\cN}\xi_jB_{ij}=0$. Differentiating the partial-fraction identity at $a_i$
for $i\in A\cap\cQ$, and evaluating its removable value at $a_i$ for $i\in A\cap\cN$, gives in both cases
\begin{equation}
 \sum_{j\in T\cap\cN}\xi_jB_{ij}=\varsigma_iP_A'(a_i).
\end{equation}
The state is therefore AME exactly when $\sum_{i\in A}\varsigma_i\beta_iP_A'(a_i)\neq0$ for every cut and every
nonzero signed $\beta$ with $G_{TA}|\beta|=0$. If this sum vanished, the entry would survive, since no factor of
Eq.~\eqref{eq:product} vanishes when $\sigma=0$. This proves Eq.~\eqref{eq:hermite}.

For the AME$(13,26)$ state, $\cQ$ is the set of nonzero squares, $P_{\cN}(z)=z(z^6+1)$, $\varsigma_a=5$ for
$a\neq0$ and $\varsigma_0=-5=8$. At a nonzero $a\in\cN$, $P_{\cN}'(a)=7$, and $5\cdot7=9$ in $\F_{13}$. At zero
$P_{\cN}'(0)=1$, which gives $8$. In a row $a\in\cQ$ the formula gives $3a/(a-b)^2$. The local translation
$y_a\mapsto y_a+10x_a$ adds $10C_{a\cdot}$ to that row, giving $3b/(a-b)^2$ by the identity
$3a/(a-b)^2+10/(a-b)=3b/(a-b)^2$ in $\F_{13}$. It creates no $H$ term because $C$ has no edges inside $\cQ$ and $B$
has no columns in $\cQ$. These are the entries of Eq.~\eqref{eq:B}.

\section{The thirty-two orbits}
\label{app:orbits}

The file \texttt{data/paper/orbits\_ame\_13\_26.txt} of the companion repository~\cite{repo} lists one
representative of each orbit of the $2496$ conditions of Sec.~\ref{sec:mixed}.
Each line gives the six retained labels in increasing order, with \texttt{a,b,c} for $10,11,12$, the signs of
$\beta$ on them, and the value $F(A,\beta)=\sum_{i\in A}\beta_iP_A'(i)$ in $\F_{13}$. Under $i\mapsto ui+v$, with
$u$ a nonzero square and $v\in\F_{13}$, the value $F$ is multiplied by $u^5$, up to the global sign of $\beta$.
For each row the $78$ images are distinct, so its stabilizer is trivial and the orbit has size $78$. The $32$
orbits are disjoint and together contain all $2496$ conditions. All listed values are nonzero.

\section{Coverage}
\label{app:coverage}

\emph{Eleven parties.} Factor $d=4^a r q$ with $4^a$ the largest power of four dividing $d$ and $q$ the product of the maximal
odd prime-power factors of $d$ that are at least five. Then $r\in\{1,2,3,6\}$.
If $q>1$, Table~\ref{tab:parents} supplies an AME$(12,q)$ parent.
Project one party for $r=1$. For $r=2,3,6$ couple the parent to the qubit seed
of Refs.~\cite{kitamura,coupled}, the ternary seed or the merged seed, of ranks
two, three and three, respectively.
In each case take the product with $a$ copies of AME$(11,4)$.
The four-level state is that of the $[[11,0,6]]_4$ code
of Ref.~\cite[Table~II]{ezerman2025}, which is not a one-qudit code and does not give AME$(12,4)$. An explicit form
is the graph state over $\F_4=\F_2[w]/(w^2+w+1)$ whose symmetric circulant adjacency matrix has first row
\texttt{00012222100}, with $2$ standing for $w$~\cite{firschingzuzic2026}.
For $q=1$, projecting one party of AME$(12,8)$ gives AME$(11,8)$. The same parent
with the two rank-three seeds gives dimensions $24$ and $48$. The four starting
dimensions $4,8,48,24$ for $r=1,2,3,6$, respectively, can each be multiplied
by any power of four.
This covers every $d\geq7$ apart from $12$.

\emph{Twelve levels at eleven parties.}
Applying Theorem~\ref{thm:coupling} with the rank-three ternary state would require three four-level branches whose reduced transitions vanish on every five-set.
Let $v_1,\ldots,v_K$ be orthonormal states of eleven four-level parties satisfying
$\Tr_{A^c}\ketbra{v_a}{v_b}=\delta_{ab}\Id_A/4^5$ for every five-party set $A$. Let $\rho$ be their equal mixture. Purifying $\rho$ with a $K$-level reference
shows that its average marginal purities are $p_l=4^{-l}$ and $p_{11-l}=(K4^l)^{-1}$ for $0\leq l\leq5$. With
$S_i$ the swap of the two copies of party $i$, the product of local antisymmetric projectors is positive, so
\begin{align}
 0&\leq2^{11}\Tr\Big[(\rho\otimes\rho)\prod_{i=1}^{11}\tfrac{\Id-S_i}{2}\Big]
   =\sum_{l=0}^{11}(-1)^l\binom{11}{l}p_l\nonumber\\
  &=-\frac{27}{512}\Big(1-\frac1K\Big),
\end{align}
which forces $K=1$.

We only need the transitions to vanish where the ternary factor allows interference.
Let $C$ be the row space of $G=[\Id_5\mid B]$ over $\F_9$, with $a+ib$ written as $a+3b$ and $i^2=-1$. Take
\[
 B=\begin{pmatrix}
 0&5&7&5&1&1\\2&1&7&7&0&4\\2&2&6&0&2&2\\
 1&7&7&2&2&6\\1&2&0&1&2&1
 \end{pmatrix}.
\]
The code is Hermitian self-orthogonal with minimum weight six.
Let $\ket{t_j}$, $j=0,1,2$, be any orthonormal basis of the corresponding rank-three stabilizer code.
Its normalized projector is five-uniform.
For the four-level graph $W$ above put $e=\texttt{12320212000}$ in the digit order $0,1,w,w+1$ and
$(c_0,c_1,c_2)=(0,1,w)$. With $\tau(z)=z+z^2$ define
\begin{align*}
 \langle y|q_j\rangle&=2^{-11}(-1)^{\tau(\sum_{a<b}W_{ab}y_a y_b+c_j e\cdot y)},\\
 \ket{\Psi}&=\frac{1}{\sqrt3}\sum_{j=0}^2\ket{t_j}\otimes\ket{q_j}.
\end{align*}
Every $W_{AT}$ has rank five for $|A|=5$ and $T=A^c$, so each $\ket{q_j}$ is a local Pauli
translate of an AME$(11,4)$ state. Writing $P$ for the ternary projector, the diagonal terms give
$\Tr_T(P/3)\otimes\Id/4^5=\Id/12^5$.

For $j\ne k$, a Pauli on $A$ can connect $\ket{t_j}$ and $\ket{t_k}$ only if it commutes with the stabilizer and lies outside it.
Thus $A$ must support a nonzero word of the Hermitian dual of $C$.
On the graph side the character sum requires a Pauli label
$(u,Wu+(c_j-c_k)e)$ supported on $A$. Rescaling removes the nonzero factor $c_j-c_k$.
The two tests are
\[
 \operatorname{rank}G_A<5,\qquad
 e_T\in\operatorname{rowspan}_{\F_4} W_{AT}.
\]
Checking the $462$ choices gives $30$ sets for the first test and $105$ for the second, with no common set.
Hence every off-diagonal term vanishes after tracing out $T$.

\emph{Thirteen parties.}
Write $d=2^a3^b m$ with $\gcd(m,6)=1$. Start with $q=m$. Multiply $q$ by $2^a$ if $a\geq3$
and by $3^b$ if $b\geq2$. For $q>1$ a parent AME$(14,q)$ follows by products
from Table~\ref{tab:parents}. The residual dimensions $r=d/q$ and
available ranks $R$ are
\[
\begin{array}{c|rrrrrr}
 r&1&2&3&4&6&12\\
 R&1&16&3&4&8&2\\
 rR&1&32&9&16&48&24
\end{array}
\]
Here the rank-$16$ qubit seed is from Ref.~\cite{coupled}. The ranks for $r=6,12$
follow from Sec.~\ref{sec:composite13}. For $r=1$ project one site of the parent. Otherwise apply
Theorem~\ref{thm:coupling} when $q\geq R$.
Since $q\geq R$ is equivalent to $d\geq rR$ and the largest $rR$ is $48$, this covers $d\geq48$. For $43\leq d\leq47$ the pairs $(r,q)$ are
$(1,43)$, $(4,11)$, $(1,45)$, $(2,23)$ and $(1,47)$, respectively, and each suffices.
Including the mixed-phase construction at $26$, the dimensions $d\geq2$
left uncovered by these constructions are
\[
 2,3,4,6,10,12,14,18,22,30,42 .
\]
\emph{Fifteen and seventeen parties.}
For $s=4,5$, take an orthonormal basis $e_j$ of an $s$-dimensional
code on fifteen $s$-level systems, an AME$(15,7)$ state $g$ and
a Pauli displacement $W$ with nonzero syndrome. Form
\[
  \frac1{\sqrt s}\sum_{j=0}^{s-1} e_j\otimes W^j g .
\]
The translates are orthogonal and have identical flat reductions on
every seven-set. The normalized code projector is seven-uniform, so
the diagonal sum is flat. Every nonzero difference of indices gives
the same syndrome line over $\mathbb F_7$. For $s=4$ the line can be
reached on $777$ seven-sets, disjoint from the $272$ sets where a
traceless logical operator on the code can survive. For $s=5$ the
corresponding counts are $799$ and $192$, again with no intersection.
Thus all cross terms vanish, giving AME$(15,28)$ and AME$(15,35)$.
Five translates of AME$(15,8)$ can interfere on $770$ sets, disjoint from the five-level code's $192$ sets. This gives AME$(15,40)$.

Now use the five branches at $35$ levels.
Append to branch $j$ the unit vector with entries $e^{2\pi ijk/5}/2$,
$0\leq k<4$, in the four-dimensional code specified in the supplement.
The five projectors average to $I_4/4$. Outside the $192$ sets the original
branch reductions coincide, so the appended code contributes its flat average.
On the $192$ sets each appended vector has a flat reduction.
The original cross terms still vanish, giving AME$(15,140)$.

\emph{Weighted branches at fifteen parties.}
The five branches of AME$(15,40)$ allow a further coupling. Write these branches as
$e_j\otimes g_j$, with $e_j$ in the five-level code.
Append a unit vector $\phi_j$ on the logical spaces of a nine-dimensional
ternary code and a seven-dimensional code on seven-level systems. This gives
\[
  \frac1{\sqrt5}\sum_{j=0}^4 e_j\otimes g_j\otimes\phi_j .
\]
Call a seven-set red if a traceless operator on the five-level
code can survive there. The cross terms vanish on every set by
the construction at $40$ levels. Off the red sets the first two
factors give the same flat reduction in each branch, so it suffices
to make the average of the five appended projectors seven-uniform.
On red sets each $g_j$ still gives a flat reduction, and the average
of the five projectors onto $e_j$ is the normalized code projector,
whose reduction is flat. Thus we need a flat reduction of each
appended vector there.

The ternary basis $|d,a\rangle$ has two indices in $\{0,1,2\}$.
We arrange that each ternary marginal is diagonal, while the
average joint state preserves $d$ and has flat logical marginals.
For this take three positive semidefinite matrices on the seven-dimensional
logical space with sum $45I_7$ and eigenvalue lists
\[
\begin{aligned}
 A&=(35,35,35,1,5,15,0),\\
 B&=(34,30,20,3,10,29,0),\\
 C&=(32,25,6,0,0,0,0).
\end{aligned}
\]
For a list $L$ with corresponding eigenbasis $v_i^L$ put
$F_L(d,k)=\sum_{a=0}^2\sqrt{L_{k+a}}|d,a\rangle\otimes v^L_{k+a}$,
starting at index zero. Use both signs in the first two expressions
and the single vector in the third,
\[
 \frac{F_A(0,0)\pm F_A(1,3)}{\sqrt{126}},\quad
 \frac{F_B(1,0)\pm F_B(2,3)}{\sqrt{126}},\quad
 \frac{F_C(2,0)}{\sqrt{63}} .
\]
Orthogonality within each eigenbasis gives diagonality. Opposite
signs cancel the terms between different $d$ blocks. Each ternary
basis entry receives weight $35/315$ and the other marginal is
$45I_7/315$. The supplement constructs the matrices on three planes
and a line. On each plane the eigenvalue differences form the sides
of a triangle, so the traceless parts can sum to zero.

The ternary operators preserving $d$ can survive on $2112$ sets,
disjoint from the $69$ sets for the seven-level logical operators.
This proves seven-uniformity of the average at dimension $21$.
The $192$ red sets avoid both the $69$ sets and the $670$ sets for
the diagonal ternary operators. Each appended vector therefore
gives a flat reduction on every red set, as required. This proves
AME$(15,840)$.

\emph{Four codes at fifteen parties.}
At $420$ levels we can dispense with the translates. Use codes
$B,Q,S,T$ of dimensions $4,5,7,9$ on systems of local dimensions
$4,5,7,3$, respectively. Keep the notation $t=3d+a$ for the
ternary basis. The supplement gives $28$ rows $(b,q,s,t,w)$
of positive weight $w$ for the state
\[
  \sum_{(b,q,s,t,w)}\sqrt{w/1260}\,
       |b\rangle_B|q\rangle_Q|s\rangle_S|t\rangle_T .
\]
The weights give uniform marginals in each label. No pair $(b,s)$
or $(q,s)$ repeats, and repeated $(b,q)$ pairs have distinct $t$
with the same $d$. Thus the $BT$ and $QT$ marginals are diagonal,
the $ST$ marginal preserves $d$, and all four single-code
marginals are flat.

The sets where a traceless logical operator on $B,Q,S$ can survive
have sizes $277,173,67$, respectively, and are pairwise disjoint.
Outside their union we need only the flat $T$ marginal.
The $591$ sets for traceless diagonal operators on $T$ are disjoint
from the sets for $B$ and $Q$. The $2130$ sets for traceless operators
preserving $d$ are disjoint from those for $S$. Hence in
each case only a flat single-code marginal is needed. The normalized
code projectors are seven-uniform, proving AME$(15,420)$.

\emph{Seventeen parties.} We pair three translates with a logical qutrit
and average over the nine basis states of two further logical qutrits.
This gives rank nine at both $24$ and $48$ levels.

At six and twelve levels we use a different coupling. Split the logical
spaces into joint eigenspaces of commuting operators. A block can then
carry a pure state on the remaining systems. Its weight contributes
to a scalar marginal on one side and a weighted projector on the other.
For example, at twelve levels the sixteen binary sectors label rows
and the nine ternary sectors label columns. Each column contains a qutrit.
Choose weighted unit vectors so each row has total weight $27$ and
the projectors in each column sum with their weights to $16I_3$.
In a four-entry column with weights $w_i$ summing to $48$, project
the four coordinate vectors orthogonally to the unit vector with
entries $\sqrt{1-w_i/16}$ and scale the projections by four.
Their squared norms are $w_i$ and their outer products sum to
$16I_3$ on the orthogonal complement. After division by $432$ both logical marginals are flat. The construction
in the supplement uses $32$ occupied blocks, each with binary multiplicity
four, giving rank $128$.
At six levels use nine equally weighted ternary sectors. In sector
$j=0,\ldots,8$, put the three logical qubits in the product of
$\cos(\theta_r)|0\rangle+\sin(\theta_r)|1\rangle$ with
$\theta_r=2^r\pi j/9$ for $r=0,1,2$. Every nonconstant coefficient
of the product projector has frequencies given by nonempty signed sums
of distinct powers $1,2,4$. None is zero modulo nine, so the average
is $I_8/8$. The vectors are real. Checking all eight choices of $X$
or $Z$ on the three qubits therefore suffices. The two unused factors
have dimensions eight and three, giving rank $9\cdot8\cdot3=216$.

\emph{From seeds to thresholds.} The following pairs $(r,R)$ give the local dimension and rank of the uniform states used below.
\begin{align*}
 N=15:\quad &(2,8),(3,9),(4,4),(5,5),(6,24),\\
 &(10,10),(12,6),(15,9),(20,2),(28,1),\\
 &(30,8),(35,1),(40,1),(42,8),(60,9),\\
 &(140,1),(420,1),(840,1),\\
 N=17:\quad &(2,64),(3,27),(4,64),(6,216),\\
 &(12,128),(24,9),(48,9).
\end{align*}
At ten levels take a Bell basis $f_0,\ldots,f_3$
on two logical qubits. Pair the $j$th basis vector of the five-level
code with $\tfrac12\sum_{k=0}^3 e^{2\pi ijk/5} f_k$ for $0\leq j<5$.
Mix the five products equally and leave the third qubit maximally
mixed. Each two-qubit projector has a constant Bell diagonal and
their average is $I_4/4$. Thus we can omit the three traceless
diagonal Paulis. The twelve remaining labels can survive on $900$
sets, disjoint from the $166$ sets for the five-level code. This gives
rank ten and hence AME$(15,110)$ with the eleven-level parent.
At $30$ and $42$ levels group one logical qubit and one qutrit
into a six-dimensional system and couple it to the five-level code
or the seven-level code, respectively, with a rank-two state. A second qubit and qutrit carry the rank-two
spin state. One qubit remains maximally mixed. The resulting rank
$2\cdot2\cdot2=8$ gives AME$(15,330)$ and AME$(15,462)$ with the AME$(16,11)$ parent.
For $(12,6)$ couple the four-dimensional binary
code to one logical qutrit with a rank-two state, and leave the
other qutrit maximally mixed. The two sets of possible interference
have sizes $270$ and $636$ and are disjoint. The normalized binary
code projector alone gives $(4,4)$.
For $(2,8)$ the supplement gives a binary stabilizer.
For $(5,5)$ tensor AME$(14,5)$~\cite[Sec.~6]{ballqmds}
with one maximally mixed system. The supplementary data list the factors and generators for each pair.
For each product of codes we expand the logical density operator in Paulis.
A physical Pauli on a retained set contributes only if it preserves each code and its logical action
has nonzero expectation. The checks exclude every nonidentity contribution on all $6435$ or $24310$ sets.

Use the parents in Table~\ref{tab:parents}. Projecting one party gives pure states at the same local dimension.
We also use AME$(15,7)$, AME$(15,8)$ and AME$(17,8)$ from the code tables~\cite{grassl15seven,grasslodd}
and AME$(17,16)$ from the extended Reed--Solomon $[17,8,10]_{16}$ code~\cite{helwigcui}.
In its equal superposition each eight-set takes every value once and no two words agree on the
other nine sites.

For each dimension $d$ keep the smallest rank $R(d)$ obtained from these inputs, with $R(1)=1$.
In increasing order of $d$, take the minimum over the listed ranks and all products $R(a)R(b)$
with $ab=d$ and $a,b>1$. Set $R(d)=1$ also if either factor is a parent dimension at least
as large as the rank on the other factor, by Theorem~\ref{thm:coupling}. Parent dimensions
include all products of the entries for $N+1$ in Table~\ref{tab:parents}.

To bound the calculation, put all maximal prime powers admitting parents from the table into their product $q$.
Then $r=d/q$ divides $840$ or $48$, respectively. Over the divisors of these two numbers the maxima
of $rR(r)$ are $1680$ and $1536$. At or above the corresponding maximum, $q\geq R(r)$.
Below these bounds, $27$ and $180$ dimensions $d\geq2$ have $R(d)>1$,
with largest values $210$ and $1524$, respectively.
For fifteen parties the list consists of the divisors of $840$
with $R(r)>1$, together with $6q$ for $q=11,13,17,19,23$ and
$90=10\cdot9$.
Thus every $d\geq211$ is covered at fifteen parties and every $d\geq1525$ at seventeen.

\section{Exact rank bounds for the linearized equations}
\label{app:rank}

The linearized AME conditions are real-linear, since a perturbation $v$ of $\psi$ enters the reductions through
$\Tr_T(v\psi^\dagger)+\Tr_T(\psi v^\dagger)$. Treating $v$ and $\bar v$ as independent variables gives a
complex-linear system whose complex kernel dimension equals the real kernel dimension of the original map. After
removing a common normalization, the amplitudes of the six-level states lie in $\mathbb K=\mathbb Q(\omega)$ with
$\omega=e^{2\pi i/3}$, so this system has a matrix $\mathsf M$ over $\mathbb K$. The state has a group of local
stabilizers, translations of the ternary digits and of those binary digits whose rows of $B$ and $H$ vanish, each
compensated by local phases. We block-diagonalize the system by the characters of this group. A pair of
conjugate sectors with complex kernel dimension $h$ contributes $2h$ real dimensions, and the self-conjugate zero
sector contributes the complex kernel dimension of its doubled system once.

For a prime $p\equiv1\pmod3$ choose $\zeta\neq1$ with $\zeta^3=1$ in $\F_p$, and map $\omega\mapsto\zeta$ and
$\bar\omega\mapsto\zeta^{-1}$ after clearing denominators. A nonzero minor after this reduction comes from a
nonzero minor over $\mathbb K$, so
\begin{equation}
 \operatorname{rank}_{\F_p}\mathsf M_p\leq\operatorname{rank}_{\mathbb K}\mathsf M,\quad
 \dim\ker_{\mathbb K}\mathsf M\leq\dim\ker_{\F_p}\mathsf M_p .
\end{equation}
In practice we reduce the sector Gram matrices $\bar{\mathsf M}^{\mathsf T}\mathsf M$. Over the complex numbers
their rank equals that of $\mathsf M$ by positivity, and reduction modulo $p$, with the conjugate coefficients
specialized before reduction, can only lower it, so the same inequality holds. We used $p=1\,000\,003$, $999\,979$ and $999\,961$, and took for each block the smallest kernel dimension found.
For the $211$ nine-party states the sum is $316$. The $1+9(6^2-1)=316$ local-unitary directions are independent
at an AME state, which gives the matching lower bound.

\raggedright
\bibliography{references}

\begin{thebibliography}{58}%
\makeatletter
\providecommand \@ifxundefined [1]{%
 \@ifx{#1\undefined}
}%
\providecommand \@ifnum [1]{%
 \ifnum #1\expandafter \@firstoftwo
 \else \expandafter \@secondoftwo
 \fi
}%
\providecommand \@ifx [1]{%
 \ifx #1\expandafter \@firstoftwo
 \else \expandafter \@secondoftwo
 \fi
}%
\providecommand \natexlab [1]{#1}%
\providecommand \enquote  [1]{``#1''}%
\providecommand \bibnamefont  [1]{#1}%
\providecommand \bibfnamefont [1]{#1}%
\providecommand \citenamefont [1]{#1}%
\providecommand \href@noop [0]{\@secondoftwo}%
\providecommand \href [0]{\begingroup \@sanitize@url \@href}%
\providecommand \@href[1]{\@@startlink{#1}\@@href}%
\providecommand \@@href[1]{\endgroup#1\@@endlink}%
\providecommand \@sanitize@url [0]{\catcode `\\12\catcode `\$12\catcode
  `\&12\catcode `\#12\catcode `\^12\catcode `\_12\catcode `\%12\relax}%
\providecommand \@@startlink[1]{}%
\providecommand \@@endlink[0]{}%
\providecommand \url  [0]{\begingroup\@sanitize@url \@url }%
\providecommand \@url [1]{\endgroup\@href {#1}{\urlprefix }}%
\providecommand \urlprefix  [0]{URL }%
\providecommand \Eprint [0]{\href }%
\providecommand \doibase [0]{https://doi.org/}%
\providecommand \selectlanguage [0]{\@gobble}%
\providecommand \bibinfo  [0]{\@secondoftwo}%
\providecommand \bibfield  [0]{\@secondoftwo}%
\providecommand \translation [1]{[#1]}%
\providecommand \BibitemOpen [0]{}%
\providecommand \bibitemStop [0]{}%
\providecommand \bibitemNoStop [0]{.\EOS\space}%
\providecommand \EOS [0]{\spacefactor3000\relax}%
\providecommand \BibitemShut  [1]{\csname bibitem#1\endcsname}%
\let\auto@bib@innerbib\@empty
\bibitem [{\citenamefont {Helwig}\ \emph {et~al.}(2012)\citenamefont {Helwig},
  \citenamefont {Cui}, \citenamefont {Latorre}, \citenamefont {Riera},\ and\
  \citenamefont {Lo}}]{helwig2012}%
  \BibitemOpen
  \bibfield  {author} {\bibinfo {author} {\bibfnamefont {W.}~\bibnamefont
  {Helwig}}, \bibinfo {author} {\bibfnamefont {W.}~\bibnamefont {Cui}},
  \bibinfo {author} {\bibfnamefont {J.~I.}\ \bibnamefont {Latorre}}, \bibinfo
  {author} {\bibfnamefont {A.}~\bibnamefont {Riera}},\ and\ \bibinfo {author}
  {\bibfnamefont {H.-K.}\ \bibnamefont {Lo}},\ }\bibfield  {title} {\bibinfo
  {title} {Absolute maximal entanglement and quantum secret sharing},\ }\href
  {https://doi.org/10.1103/PhysRevA.86.052335} {\bibfield  {journal} {\bibinfo
  {journal} {Phys. Rev. A}\ }\textbf {\bibinfo {volume} {86}},\ \bibinfo
  {pages} {052335} (\bibinfo {year} {2012})},\ \Eprint
  {https://arxiv.org/abs/1204.2289} {arXiv:1204.2289} \BibitemShut {NoStop}%
\bibitem [{\citenamefont {Huber}\ and\ \citenamefont
  {Grassl}(2020)}]{hubergrassl}%
  \BibitemOpen
  \bibfield  {author} {\bibinfo {author} {\bibfnamefont {F.}~\bibnamefont
  {Huber}}\ and\ \bibinfo {author} {\bibfnamefont {M.}~\bibnamefont {Grassl}},\
  }\bibfield  {title} {\bibinfo {title} {Quantum codes of maximal distance and
  highly entangled subspaces},\ }\href
  {https://doi.org/10.22331/q-2020-06-18-284} {\bibfield  {journal} {\bibinfo
  {journal} {Quantum}\ }\textbf {\bibinfo {volume} {4}},\ \bibinfo {pages}
  {284} (\bibinfo {year} {2020})},\ \Eprint {https://arxiv.org/abs/1907.07733}
  {arXiv:1907.07733} \BibitemShut {NoStop}%
\bibitem [{\citenamefont {Rajchel-Mieldzio{\'c}}\ \emph
  {et~al.}(2026)\citenamefont {Rajchel-Mieldzio{\'c}}, \citenamefont
  {Bistro{\'n}}, \citenamefont {Rico}, \citenamefont {Lakshminarayan},\ and\
  \citenamefont {{\.Z}yczkowski}}]{survey}%
  \BibitemOpen
  \bibfield  {author} {\bibinfo {author} {\bibfnamefont {G.}~\bibnamefont
  {Rajchel-Mieldzio{\'c}}}, \bibinfo {author} {\bibfnamefont {R.}~\bibnamefont
  {Bistro{\'n}}}, \bibinfo {author} {\bibfnamefont {A.}~\bibnamefont {Rico}},
  \bibinfo {author} {\bibfnamefont {A.}~\bibnamefont {Lakshminarayan}},\ and\
  \bibinfo {author} {\bibfnamefont {K.}~\bibnamefont {{\.Z}yczkowski}},\
  }\bibfield  {title} {\bibinfo {title} {Absolutely maximally entangled pure
  states of multipartite quantum systems},\ }\href
  {https://doi.org/10.1088/1361-6633/ae672a} {\bibfield  {journal} {\bibinfo
  {journal} {Rep. Prog. Phys.}\ }\textbf {\bibinfo {volume} {89}},\ \bibinfo
  {pages} {057601} (\bibinfo {year} {2026})},\ \Eprint
  {https://arxiv.org/abs/2508.04777} {arXiv:2508.04777} \BibitemShut {NoStop}%
\bibitem [{\citenamefont {Lim}\ and\ \citenamefont {Lo}(2026)}]{limlo2026}%
  \BibitemOpen
  \bibfield  {author} {\bibinfo {author} {\bibfnamefont {Z.~L.}\ \bibnamefont
  {Lim}}\ and\ \bibinfo {author} {\bibfnamefont {H.-K.}\ \bibnamefont {Lo}},\
  }\bibfield  {title} {\bibinfo {title} {Encrypted cloning, absolute maximal
  entanglement and quantum secret sharing},\ }\href
  {https://doi.org/10.1103/2p1t-wqk3} {\bibfield  {journal} {\bibinfo
  {journal} {Phys. Rev. A}\ }\textbf {\bibinfo {volume} {114}},\ \bibinfo
  {pages} {062438} (\bibinfo {year} {2026})},\ \Eprint
  {https://arxiv.org/abs/2605.26866} {arXiv:2605.26866} \BibitemShut {NoStop}%
\bibitem [{\citenamefont {Casas}\ \emph {et~al.}(2026)\citenamefont {Casas},
  \citenamefont {Rajchel-Mieldzio{\'c}}, \citenamefont {Rather}, \citenamefont
  {P{\l}odzie{\'n}}, \citenamefont {Bruzda}, \citenamefont {Cervera-Lierta},\
  and\ \citenamefont {{\.Z}yczkowski}}]{casas2026}%
  \BibitemOpen
  \bibfield  {author} {\bibinfo {author} {\bibfnamefont {B.}~\bibnamefont
  {Casas}}, \bibinfo {author} {\bibfnamefont {G.}~\bibnamefont
  {Rajchel-Mieldzio{\'c}}}, \bibinfo {author} {\bibfnamefont {S.~A.}\
  \bibnamefont {Rather}}, \bibinfo {author} {\bibfnamefont {M.}~\bibnamefont
  {P{\l}odzie{\'n}}}, \bibinfo {author} {\bibfnamefont {W.}~\bibnamefont
  {Bruzda}}, \bibinfo {author} {\bibfnamefont {A.}~\bibnamefont
  {Cervera-Lierta}},\ and\ \bibinfo {author} {\bibfnamefont {K.}~\bibnamefont
  {{\.Z}yczkowski}},\ }\bibfield  {title} {\bibinfo {title} {Quantum circuits
  for high-dimensional absolutely maximally entangled states},\ }\href
  {https://doi.org/10.1088/2058-9565/ae46d6} {\bibfield  {journal} {\bibinfo
  {journal} {Quantum Sci. Technol.}\ }\textbf {\bibinfo {volume} {11}},\
  \bibinfo {pages} {025011} (\bibinfo {year} {2026})},\ \Eprint
  {https://arxiv.org/abs/2504.05394} {arXiv:2504.05394} \BibitemShut {NoStop}%
\bibitem [{\citenamefont {P{\l}odzie{\'n}}\ \emph {et~al.}(2026)\citenamefont
  {P{\l}odzie{\'n}}, \citenamefont {Rajchel-Mieldzio{\'c}},\ and\ \citenamefont
  {{\.Z}yczkowski}}]{analog2026}%
  \BibitemOpen
  \bibfield  {author} {\bibinfo {author} {\bibfnamefont {M.}~\bibnamefont
  {P{\l}odzie{\'n}}}, \bibinfo {author} {\bibfnamefont {G.}~\bibnamefont
  {Rajchel-Mieldzio{\'c}}},\ and\ \bibinfo {author} {\bibfnamefont
  {K.}~\bibnamefont {{\.Z}yczkowski}},\ }\href@noop {} {\bibinfo {title}
  {Analog preparation of absolutely maximally entangled states}} (\bibinfo
  {year} {2026}),\ \Eprint {https://arxiv.org/abs/2611.37787}
  {arXiv:2611.37787} \BibitemShut {NoStop}%
\bibitem [{\citenamefont {Scott}(2004)}]{scott}%
  \BibitemOpen
  \bibfield  {author} {\bibinfo {author} {\bibfnamefont {A.~J.}\ \bibnamefont
  {Scott}},\ }\bibfield  {title} {\bibinfo {title} {Multipartite entanglement,
  quantum-error-correcting codes, and entangling power of quantum evolutions},\
  }\href {https://doi.org/10.1103/PhysRevA.69.052330} {\bibfield  {journal}
  {\bibinfo  {journal} {Phys. Rev. A}\ }\textbf {\bibinfo {volume} {69}},\
  \bibinfo {pages} {052330} (\bibinfo {year} {2004})},\ \Eprint
  {https://arxiv.org/abs/quant-ph/0310137} {arXiv:quant-ph/0310137}
  \BibitemShut {NoStop}%
\bibitem [{\citenamefont {Goyeneche}\ and\ \citenamefont
  {{\.Z}yczkowski}(2014)}]{goyeneche2014}%
  \BibitemOpen
  \bibfield  {author} {\bibinfo {author} {\bibfnamefont {D.}~\bibnamefont
  {Goyeneche}}\ and\ \bibinfo {author} {\bibfnamefont {K.}~\bibnamefont
  {{\.Z}yczkowski}},\ }\bibfield  {title} {\bibinfo {title} {Genuinely
  multipartite entangled states and orthogonal arrays},\ }\href
  {https://doi.org/10.1103/PhysRevA.90.022316} {\bibfield  {journal} {\bibinfo
  {journal} {Phys. Rev. A}\ }\textbf {\bibinfo {volume} {90}},\ \bibinfo
  {pages} {022316} (\bibinfo {year} {2014})},\ \Eprint
  {https://arxiv.org/abs/1404.3586} {arXiv:1404.3586} \BibitemShut {NoStop}%
\bibitem [{\citenamefont {Huber}\ and\ \citenamefont
  {Wyderka}(2026)}]{ame_table}%
  \BibitemOpen
  \bibfield  {author} {\bibinfo {author} {\bibfnamefont {F.}~\bibnamefont
  {Huber}}\ and\ \bibinfo {author} {\bibfnamefont {N.}~\bibnamefont
  {Wyderka}},\ }\href@noop {} {\bibinfo {title} {Table of {AME} states}}
  (\bibinfo {year} {2026}),\ \bibinfo {note}
  {\href{https://huberfe.github.io/table.html}{Table website}, source commit
  \texttt{f88c4d3063397dbefa37252a2077088b7291815a} (8 June 2026), accessed 30
  November 2026}\BibitemShut {NoStop}%
\bibitem [{\citenamefont {Helwig}\ and\ \citenamefont {Cui}(2013)}]{helwigcui}%
  \BibitemOpen
  \bibfield  {author} {\bibinfo {author} {\bibfnamefont {W.}~\bibnamefont
  {Helwig}}\ and\ \bibinfo {author} {\bibfnamefont {W.}~\bibnamefont {Cui}},\
  }\href@noop {} {\bibinfo {title} {Absolutely maximally entangled states:
  Existence and applications}} (\bibinfo {year} {2013}),\ \Eprint
  {https://arxiv.org/abs/1306.2536} {arXiv:1306.2536} \BibitemShut {NoStop}%
\bibitem [{\citenamefont {Hontarenko}\ and\ \citenamefont
  {{\.Z}yczkowski}(2026{\natexlab{a}})}]{hz}%
  \BibitemOpen
  \bibfield  {author} {\bibinfo {author} {\bibfnamefont {M.}~\bibnamefont
  {Hontarenko}}\ and\ \bibinfo {author} {\bibfnamefont {K.}~\bibnamefont
  {{\.Z}yczkowski}},\ }\href@noop {} {\bibinfo {title} {Absolutely maximally
  entangled states for odd prime power local dimension}} (\bibinfo {year}
  {2026}{\natexlab{a}}),\ \Eprint {https://arxiv.org/abs/2609.11796v2}
  {arXiv:2609.11796v2} \BibitemShut {NoStop}%
\bibitem [{\citenamefont {Helwig}(2013)}]{helwig2013}%
  \BibitemOpen
  \bibfield  {author} {\bibinfo {author} {\bibfnamefont {W.}~\bibnamefont
  {Helwig}},\ }\href@noop {} {\bibinfo {title} {Absolutely maximally entangled
  qudit graph states}} (\bibinfo {year} {2013}),\ \Eprint
  {https://arxiv.org/abs/1306.2879} {arXiv:1306.2879} \BibitemShut {NoStop}%
\bibitem [{\citenamefont {Shi}\ \emph {et~al.}(2021)\citenamefont {Shi},
  \citenamefont {Li}, \citenamefont {Chen},\ and\ \citenamefont
  {Zhang}}]{shi2021masking}%
  \BibitemOpen
  \bibfield  {author} {\bibinfo {author} {\bibfnamefont {F.}~\bibnamefont
  {Shi}}, \bibinfo {author} {\bibfnamefont {M.-S.}\ \bibnamefont {Li}},
  \bibinfo {author} {\bibfnamefont {L.}~\bibnamefont {Chen}},\ and\ \bibinfo
  {author} {\bibfnamefont {X.}~\bibnamefont {Zhang}},\ }\bibfield  {title}
  {\bibinfo {title} {$k$-uniform quantum information masking},\ }\href
  {https://doi.org/10.1103/PhysRevA.104.032601} {\bibfield  {journal} {\bibinfo
   {journal} {Phys. Rev. A}\ }\textbf {\bibinfo {volume} {104}},\ \bibinfo
  {pages} {032601} (\bibinfo {year} {2021})},\ \Eprint
  {https://arxiv.org/abs/2009.12497} {arXiv:2009.12497} \BibitemShut {NoStop}%
\bibitem [{\citenamefont {Higuchi}\ and\ \citenamefont
  {Sudbery}(2000)}]{higuchi}%
  \BibitemOpen
  \bibfield  {author} {\bibinfo {author} {\bibfnamefont {A.}~\bibnamefont
  {Higuchi}}\ and\ \bibinfo {author} {\bibfnamefont {A.}~\bibnamefont
  {Sudbery}},\ }\bibfield  {title} {\bibinfo {title} {How entangled can two
  couples get?},\ }\href {https://doi.org/10.1016/S0375-9601(00)00480-1}
  {\bibfield  {journal} {\bibinfo  {journal} {Physics Letters A}\ }\textbf
  {\bibinfo {volume} {273}},\ \bibinfo {pages} {213} (\bibinfo {year}
  {2000})},\ \Eprint {https://arxiv.org/abs/quant-ph/0005013}
  {arXiv:quant-ph/0005013} \BibitemShut {NoStop}%
\bibitem [{\citenamefont {Rains}(1999)}]{rains}%
  \BibitemOpen
  \bibfield  {author} {\bibinfo {author} {\bibfnamefont {E.~M.}\ \bibnamefont
  {Rains}},\ }\bibfield  {title} {\bibinfo {title} {Quantum shadow
  enumerators},\ }\href {https://doi.org/10.1109/18.796376} {\bibfield
  {journal} {\bibinfo  {journal} {IEEE Trans. Inf. Theory}\ }\textbf {\bibinfo
  {volume} {45}},\ \bibinfo {pages} {2361} (\bibinfo {year} {1999})},\ \Eprint
  {https://arxiv.org/abs/quant-ph/9611001} {arXiv:quant-ph/9611001}
  \BibitemShut {NoStop}%
\bibitem [{\citenamefont {Huber}\ \emph {et~al.}(2017)\citenamefont {Huber},
  \citenamefont {G{\"u}hne},\ and\ \citenamefont {Siewert}}]{hgs7}%
  \BibitemOpen
  \bibfield  {author} {\bibinfo {author} {\bibfnamefont {F.}~\bibnamefont
  {Huber}}, \bibinfo {author} {\bibfnamefont {O.}~\bibnamefont {G{\"u}hne}},\
  and\ \bibinfo {author} {\bibfnamefont {J.}~\bibnamefont {Siewert}},\
  }\bibfield  {title} {\bibinfo {title} {Absolutely maximally entangled states
  of seven qubits do not exist},\ }\href
  {https://doi.org/10.1103/PhysRevLett.118.200502} {\bibfield  {journal}
  {\bibinfo  {journal} {Phys. Rev. Lett.}\ }\textbf {\bibinfo {volume} {118}},\
  \bibinfo {pages} {200502} (\bibinfo {year} {2017})},\ \Eprint
  {https://arxiv.org/abs/1608.06228} {arXiv:1608.06228} \BibitemShut {NoStop}%
\bibitem [{\citenamefont {Huber}\ \emph {et~al.}(2018)\citenamefont {Huber},
  \citenamefont {Eltschka}, \citenamefont {Siewert},\ and\ \citenamefont
  {G{\"u}hne}}]{shadowbounds}%
  \BibitemOpen
  \bibfield  {author} {\bibinfo {author} {\bibfnamefont {F.}~\bibnamefont
  {Huber}}, \bibinfo {author} {\bibfnamefont {C.}~\bibnamefont {Eltschka}},
  \bibinfo {author} {\bibfnamefont {J.}~\bibnamefont {Siewert}},\ and\ \bibinfo
  {author} {\bibfnamefont {O.}~\bibnamefont {G{\"u}hne}},\ }\bibfield  {title}
  {\bibinfo {title} {Bounds on absolutely maximally entangled states from
  shadow inequalities, and the quantum {MacWilliams} identity},\ }\href
  {https://doi.org/10.1088/1751-8121/aaade5} {\bibfield  {journal} {\bibinfo
  {journal} {J. Phys. A: Math. Theor.}\ }\textbf {\bibinfo {volume} {51}},\
  \bibinfo {pages} {175301} (\bibinfo {year} {2018})},\ \Eprint
  {https://arxiv.org/abs/1708.06298} {arXiv:1708.06298} \BibitemShut {NoStop}%
\bibitem [{\citenamefont {Looi}\ and\ \citenamefont {Griffiths}(2011)}]{looi}%
  \BibitemOpen
  \bibfield  {author} {\bibinfo {author} {\bibfnamefont {S.~Y.}\ \bibnamefont
  {Looi}}\ and\ \bibinfo {author} {\bibfnamefont {R.~B.}\ \bibnamefont
  {Griffiths}},\ }\bibfield  {title} {\bibinfo {title} {Tripartite entanglement
  in qudit stabilizer states and application in quantum error correction},\
  }\href {https://doi.org/10.1103/PhysRevA.84.052306} {\bibfield  {journal}
  {\bibinfo  {journal} {Phys. Rev. A}\ }\textbf {\bibinfo {volume} {84}},\
  \bibinfo {pages} {052306} (\bibinfo {year} {2011})},\ \Eprint
  {https://arxiv.org/abs/1107.1761} {arXiv:1107.1761} \BibitemShut {NoStop}%
\bibitem [{\citenamefont {Cha}(2026)}]{cha}%
  \BibitemOpen
  \bibfield  {author} {\bibinfo {author} {\bibfnamefont {H.}~\bibnamefont
  {Cha}},\ }\href@noop {} {\bibinfo {title} {Non-existence of stabilizer
  absolutely maximally entangled states across infinitely many configurations}}
  (\bibinfo {year} {2026}),\ \Eprint {https://arxiv.org/abs/2603.13442}
  {arXiv:2603.13442} \BibitemShut {NoStop}%
\bibitem [{\citenamefont {Dahbi}(2026)}]{dahbi}%
  \BibitemOpen
  \bibfield  {author} {\bibinfo {author} {\bibfnamefont {Z.}~\bibnamefont
  {Dahbi}},\ }\href@noop {} {\bibinfo {title} {Exact entanglement trade-offs in
  qutrit and composite-dimensional stabilizer states}} (\bibinfo {year}
  {2026}),\ \Eprint {https://arxiv.org/abs/2605.05167} {arXiv:2605.05167}
  \BibitemShut {NoStop}%
\bibitem [{\citenamefont {W{\'o}jcik}\ \emph {et~al.}(2026)\citenamefont
  {W{\'o}jcik}, \citenamefont {Makuta}, \citenamefont {Bruzda},\ and\
  \citenamefont {Augusiak}}]{wojcik2026}%
  \BibitemOpen
  \bibfield  {author} {\bibinfo {author} {\bibfnamefont {J.}~\bibnamefont
  {W{\'o}jcik}}, \bibinfo {author} {\bibfnamefont {O.}~\bibnamefont {Makuta}},
  \bibinfo {author} {\bibfnamefont {W.}~\bibnamefont {Bruzda}},\ and\ \bibinfo
  {author} {\bibfnamefont {R.}~\bibnamefont {Augusiak}},\ }\href@noop {}
  {\bibinfo {title} {On non-existence of absolutely maximally entangled
  canonical graph states in even local dimensions}} (\bibinfo {year} {2026}),\
  \Eprint {https://arxiv.org/abs/2603.18193} {arXiv:2603.18193} \BibitemShut
  {NoStop}%
\bibitem [{\citenamefont {Shi}\ \emph {et~al.}(2026)\citenamefont {Shi},
  \citenamefont {Zhang}, \citenamefont {Zhao},\ and\ \citenamefont
  {Li}}]{shi7}%
  \BibitemOpen
  \bibfield  {author} {\bibinfo {author} {\bibfnamefont {F.}~\bibnamefont
  {Shi}}, \bibinfo {author} {\bibfnamefont {X.}~\bibnamefont {Zhang}}, \bibinfo
  {author} {\bibfnamefont {Q.}~\bibnamefont {Zhao}},\ and\ \bibinfo {author}
  {\bibfnamefont {L.}~\bibnamefont {Li}},\ }\href@noop {} {\bibinfo {title}
  {Complete existence classification of seven-partite absolutely maximally
  entangled states}} (\bibinfo {year} {2026}),\ \Eprint
  {https://arxiv.org/abs/2608.01011} {arXiv:2608.01011} \BibitemShut {NoStop}%
\bibitem [{\citenamefont {Kitamura}(2026{\natexlab{a}})}]{kitamura}%
  \BibitemOpen
  \bibfield  {author} {\bibinfo {author} {\bibfnamefont {K.}~\bibnamefont
  {Kitamura}},\ }\href
  {https://github.com/KitaKen1/ame-11-10-lean/tree/6b7d009a43970587a3386b690221bec4339ce271}
  {\bibinfo {title} {A {Lean} proof of {AME}(11,10)}} (\bibinfo {year}
  {2026}{\natexlab{a}}),\ \bibinfo {note} {commit
  \texttt{6b7d009a43970587a3386b690221bec4339ce271}, 22 September
  2026}\BibitemShut {NoStop}%
\bibitem [{\citenamefont {{{Atlas} contributors}}(2026)}]{atlas}%
  \BibitemOpen
  \bibfield  {author} {\bibinfo {author} {\bibnamefont {{{Atlas}
  contributors}}},\ }\href@noop {} {\bibinfo {title} {{Lean} proof of an
  {AME}(9,10) state ({Open Quantum Problem}~35)}} (\bibinfo {year} {2026}),\
  \bibinfo {note}
  {\href{https://github.com/facebookresearch/atlas-lean/blob/223d8bc0879b8ddd5b5c935ffe2a3a35f6e0b86d/Atlas/FC/OpenQuantumProblem35_ame_9_10_open_solution.lean}{\texttt{facebookresearch/atlas-lean}},
  commit \texttt{223d8bc0879b}, and its adaptation in
  \href{https://github.com/niketp03/atlas-fc-verified/blob/15e4b3a7584e218cec531aeaf71cce72a8a9ecb1/AtlasFCSolutions/Oqp35.lean}{\texttt{niketp03/atlas-fc-verified}},
  \texttt{AtlasFCSolutions/Oqp35.lean}, commit
  \texttt{15e4b3a7584e}}\BibitemShut {NoStop}%
\bibitem [{\citenamefont {Moalla}\ \emph {et~al.}(2026)\citenamefont {Moalla},
  \citenamefont {Rammal}, \citenamefont {Patel}, \citenamefont {Munos},\ and\
  \citenamefont {Kempe}}]{h1}%
  \BibitemOpen
  \bibfield  {author} {\bibinfo {author} {\bibfnamefont {S.}~\bibnamefont
  {Moalla}}, \bibinfo {author} {\bibfnamefont {A.}~\bibnamefont {Rammal}},
  \bibinfo {author} {\bibfnamefont {N.}~\bibnamefont {Patel}}, \bibinfo
  {author} {\bibfnamefont {R.}~\bibnamefont {Munos}},\ and\ \bibinfo {author}
  {\bibfnamefont {J.}~\bibnamefont {Kempe}},\ }\href@noop {} {\bibinfo {title}
  {h1: A taste of the bitter lesson in automated theorem proving}} (\bibinfo
  {year} {2026}),\ \Eprint {https://arxiv.org/abs/2610.35962}
  {arXiv:2610.35962} \BibitemShut {NoStop}%
\bibitem [{\citenamefont {Pandya}(2026{\natexlab{a}})}]{coupled}%
  \BibitemOpen
  \bibfield  {author} {\bibinfo {author} {\bibfnamefont {P.}~\bibnamefont
  {Pandya}},\ }\href@noop {} {\bibinfo {title} {Explicit absolutely maximally
  entangled states in dimensions twice a prime power}} (\bibinfo {year}
  {2026}{\natexlab{a}}),\ \Eprint {https://arxiv.org/abs/2611.17216}
  {arXiv:2611.17216} \BibitemShut {NoStop}%
\bibitem [{\citenamefont {Kitamura}(2026{\natexlab{b}})}]{kitamura96}%
  \BibitemOpen
  \bibfield  {author} {\bibinfo {author} {\bibfnamefont {K.}~\bibnamefont
  {Kitamura}},\ }\href
  {https://github.com/KitaKen1/ame-9-6-lean/tree/500ee827dffbeed9bb2ed502adcd6690943a7463}
  {\bibinfo {title} {A {Lean} proof of an {AME}(9,6) state}} (\bibinfo {year}
  {2026}{\natexlab{b}}),\ \bibinfo {note} {commit
  \texttt{500ee827dffbeed9bb2ed502adcd6690943a7463}, 23 September
  2026}\BibitemShut {NoStop}%
\bibitem [{\citenamefont {Hontarenko}\ and\ \citenamefont
  {{\.Z}yczkowski}(2026{\natexlab{b}})}]{hzlatin}%
  \BibitemOpen
  \bibfield  {author} {\bibinfo {author} {\bibfnamefont {M.}~\bibnamefont
  {Hontarenko}}\ and\ \bibinfo {author} {\bibfnamefont {K.}~\bibnamefont
  {{\.Z}yczkowski}},\ }\href@noop {} {\bibinfo {title} {Fractional and quantum
  {Latin} squares: real solutions of quantum 36 officers problem}} (\bibinfo
  {year} {2026}{\natexlab{b}}),\ \Eprint {https://arxiv.org/abs/2610.17170}
  {arXiv:2610.17170} \BibitemShut {NoStop}%
\bibitem [{\citenamefont {Raissi}\ \emph {et~al.}(2020)\citenamefont {Raissi},
  \citenamefont {Teixid{\'o}}, \citenamefont {Gogolin},\ and\ \citenamefont
  {Ac{\'\i}n}}]{raissi2020}%
  \BibitemOpen
  \bibfield  {author} {\bibinfo {author} {\bibfnamefont {Z.}~\bibnamefont
  {Raissi}}, \bibinfo {author} {\bibfnamefont {A.}~\bibnamefont {Teixid{\'o}}},
  \bibinfo {author} {\bibfnamefont {C.}~\bibnamefont {Gogolin}},\ and\ \bibinfo
  {author} {\bibfnamefont {A.}~\bibnamefont {Ac{\'\i}n}},\ }\bibfield  {title}
  {\bibinfo {title} {Constructions of $k$-uniform and absolutely maximally
  entangled states beyond maximum distance codes},\ }\href
  {https://doi.org/10.1103/PhysRevResearch.2.033411} {\bibfield  {journal}
  {\bibinfo  {journal} {Phys. Rev. Research}\ }\textbf {\bibinfo {volume}
  {2}},\ \bibinfo {pages} {033411} (\bibinfo {year} {2020})},\ \Eprint
  {https://arxiv.org/abs/1910.12789} {arXiv:1910.12789} \BibitemShut {NoStop}%
\bibitem [{\citenamefont {Feng}\ \emph {et~al.}(2023)\citenamefont {Feng},
  \citenamefont {Jin}, \citenamefont {Xing},\ and\ \citenamefont
  {Yuan}}]{heterogeneous2023}%
  \BibitemOpen
  \bibfield  {author} {\bibinfo {author} {\bibfnamefont {K.}~\bibnamefont
  {Feng}}, \bibinfo {author} {\bibfnamefont {L.}~\bibnamefont {Jin}}, \bibinfo
  {author} {\bibfnamefont {C.}~\bibnamefont {Xing}},\ and\ \bibinfo {author}
  {\bibfnamefont {C.}~\bibnamefont {Yuan}},\ }\bibfield  {title} {\bibinfo
  {title} {Constructions of $k$-uniform states in heterogeneous systems},\
  }\href {https://doi.org/10.1109/TIT.2023.3282221} {\bibfield  {journal}
  {\bibinfo  {journal} {IEEE Trans. Inf. Theory}\ }\textbf {\bibinfo {volume}
  {69}},\ \bibinfo {pages} {5845} (\bibinfo {year} {2023})},\ \Eprint
  {https://arxiv.org/abs/2305.12769} {arXiv:2305.12769} \BibitemShut {NoStop}%
\bibitem [{\citenamefont {Rains}(1998)}]{rains1998we}%
  \BibitemOpen
  \bibfield  {author} {\bibinfo {author} {\bibfnamefont {E.~M.}\ \bibnamefont
  {Rains}},\ }\bibfield  {title} {\bibinfo {title} {Quantum weight
  enumerators},\ }\href {https://doi.org/10.1109/18.681316} {\bibfield
  {journal} {\bibinfo  {journal} {IEEE Trans. Inf. Theory}\ }\textbf {\bibinfo
  {volume} {44}},\ \bibinfo {pages} {1388} (\bibinfo {year} {1998})},\ \Eprint
  {https://arxiv.org/abs/quant-ph/9612015} {arXiv:quant-ph/9612015}
  \BibitemShut {NoStop}%
\bibitem [{\citenamefont {Antipin}(2024)}]{antipin}%
  \BibitemOpen
  \bibfield  {author} {\bibinfo {author} {\bibfnamefont {K.~V.}\ \bibnamefont
  {Antipin}},\ }\bibfield  {title} {\bibinfo {title} {On generating $r$-uniform
  subspaces with the isometric mapping method},\ }\href
  {https://doi.org/10.1142/S0217732323501857} {\bibfield  {journal} {\bibinfo
  {journal} {Modern Physics Letters A}\ }\textbf {\bibinfo {volume} {39}},\
  \bibinfo {pages} {2350185} (\bibinfo {year} {2024})},\ \Eprint
  {https://arxiv.org/abs/2301.03120} {arXiv:2301.03120} \BibitemShut {NoStop}%
\bibitem [{\citenamefont {K{\l}obus}\ \emph {et~al.}(2019)\citenamefont
  {K{\l}obus}, \citenamefont {Burchardt}, \citenamefont {Ko{\l}odziejski},
  \citenamefont {Pandit}, \citenamefont {V{\'e}rtesi}, \citenamefont
  {{\.Z}yczkowski},\ and\ \citenamefont {Laskowski}}]{klobus2019mixed}%
  \BibitemOpen
  \bibfield  {author} {\bibinfo {author} {\bibfnamefont {W.}~\bibnamefont
  {K{\l}obus}}, \bibinfo {author} {\bibfnamefont {A.}~\bibnamefont
  {Burchardt}}, \bibinfo {author} {\bibfnamefont {A.}~\bibnamefont
  {Ko{\l}odziejski}}, \bibinfo {author} {\bibfnamefont {M.}~\bibnamefont
  {Pandit}}, \bibinfo {author} {\bibfnamefont {T.}~\bibnamefont {V{\'e}rtesi}},
  \bibinfo {author} {\bibfnamefont {K.}~\bibnamefont {{\.Z}yczkowski}},\ and\
  \bibinfo {author} {\bibfnamefont {W.}~\bibnamefont {Laskowski}},\ }\bibfield
  {title} {\bibinfo {title} {$k$-uniform mixed states},\ }\href
  {https://doi.org/10.1103/PhysRevA.100.032112} {\bibfield  {journal} {\bibinfo
   {journal} {Phys. Rev. A}\ }\textbf {\bibinfo {volume} {100}},\ \bibinfo
  {pages} {032112} (\bibinfo {year} {2019})},\ \Eprint
  {https://arxiv.org/abs/1906.01311} {arXiv:1906.01311} \BibitemShut {NoStop}%
\bibitem [{\citenamefont {Zhang}\ \emph {et~al.}(2024)\citenamefont {Zhang},
  \citenamefont {Pang}, \citenamefont {Fei},\ and\ \citenamefont
  {Zheng}}]{zhang2024mixed}%
  \BibitemOpen
  \bibfield  {author} {\bibinfo {author} {\bibfnamefont {X.}~\bibnamefont
  {Zhang}}, \bibinfo {author} {\bibfnamefont {S.}~\bibnamefont {Pang}},
  \bibinfo {author} {\bibfnamefont {S.-M.}\ \bibnamefont {Fei}},\ and\ \bibinfo
  {author} {\bibfnamefont {Z.-J.}\ \bibnamefont {Zheng}},\ }\bibfield  {title}
  {\bibinfo {title} {Purity and construction of arbitrary dimensional
  $k$-uniform mixed states},\ }\href {https://doi.org/10.1002/qute.202400245}
  {\bibfield  {journal} {\bibinfo  {journal} {Advanced Quantum Technologies}\
  }\textbf {\bibinfo {volume} {7}},\ \bibinfo {pages} {2400245} (\bibinfo
  {year} {2024})},\ \Eprint {https://arxiv.org/abs/2408.15515}
  {arXiv:2408.15515} \BibitemShut {NoStop}%
\bibitem [{\citenamefont {Bahramgiri}\ and\ \citenamefont
  {Beigi}(2006)}]{bahramgiri}%
  \BibitemOpen
  \bibfield  {author} {\bibinfo {author} {\bibfnamefont {M.}~\bibnamefont
  {Bahramgiri}}\ and\ \bibinfo {author} {\bibfnamefont {S.}~\bibnamefont
  {Beigi}},\ }\href@noop {} {\bibinfo {title} {Graph states under the action of
  local clifford group in non-binary case}} (\bibinfo {year} {2006}),\ \Eprint
  {https://arxiv.org/abs/quant-ph/0610267} {arXiv:quant-ph/0610267}
  \BibitemShut {NoStop}%
\bibitem [{\citenamefont {Ketkar}\ \emph {et~al.}(2006)\citenamefont {Ketkar},
  \citenamefont {Klappenecker}, \citenamefont {Kumar},\ and\ \citenamefont
  {Sarvepalli}}]{ketkar2006}%
  \BibitemOpen
  \bibfield  {author} {\bibinfo {author} {\bibfnamefont {A.}~\bibnamefont
  {Ketkar}}, \bibinfo {author} {\bibfnamefont {A.}~\bibnamefont
  {Klappenecker}}, \bibinfo {author} {\bibfnamefont {S.}~\bibnamefont
  {Kumar}},\ and\ \bibinfo {author} {\bibfnamefont {P.~K.}\ \bibnamefont
  {Sarvepalli}},\ }\bibfield  {title} {\bibinfo {title} {Nonbinary stabilizer
  codes over finite fields},\ }\href {https://doi.org/10.1109/TIT.2006.883612}
  {\bibfield  {journal} {\bibinfo  {journal} {IEEE Trans. Inf. Theory}\
  }\textbf {\bibinfo {volume} {52}},\ \bibinfo {pages} {4892} (\bibinfo {year}
  {2006})},\ \Eprint {https://arxiv.org/abs/quant-ph/0508070}
  {arXiv:quant-ph/0508070} \BibitemShut {NoStop}%
\bibitem [{\citenamefont {Grassl}(2020)}]{grassl13one}%
  \BibitemOpen
  \bibfield  {author} {\bibinfo {author} {\bibfnamefont {M.}~\bibnamefont
  {Grassl}},\ }\href {https://www.codetables.de/QECC/QECC.php?q=9&n=13&k=1}
  {\bibinfo {title} {Bounds on the minimum distance of quantum codes:
  $[[13,1,5]]_3$}},\ \bibinfo {howpublished} {Code Tables} (\bibinfo {year}
  {2020}),\ \bibinfo {note} {stabilizer matrix dated 16 November 2020, accessed
  11 December 2026}\BibitemShut {NoStop}%
\bibitem [{\citenamefont {Ning}\ \emph {et~al.}(2026)\citenamefont {Ning},
  \citenamefont {Shi}, \citenamefont {Luo},\ and\ \citenamefont
  {Zhang}}]{ning2026lp}%
  \BibitemOpen
  \bibfield  {author} {\bibinfo {author} {\bibfnamefont {Y.}~\bibnamefont
  {Ning}}, \bibinfo {author} {\bibfnamefont {F.}~\bibnamefont {Shi}}, \bibinfo
  {author} {\bibfnamefont {T.}~\bibnamefont {Luo}},\ and\ \bibinfo {author}
  {\bibfnamefont {X.}~\bibnamefont {Zhang}},\ }\bibfield  {title} {\bibinfo
  {title} {Linear programming bounds on $k$-uniform states},\ }\href
  {https://doi.org/10.1109/TIT.2026.3706667} {\bibfield  {journal} {\bibinfo
  {journal} {IEEE Trans. Inf. Theory}\ }\textbf {\bibinfo {volume} {72}},\
  \bibinfo {pages} {6702} (\bibinfo {year} {2026})},\ \Eprint
  {https://arxiv.org/abs/2503.02222} {arXiv:2503.02222} \BibitemShut {NoStop}%
\bibitem [{\citenamefont {Bevins}\ and\ \citenamefont {Bidav}(2026)}]{bb}%
  \BibitemOpen
  \bibfield  {author} {\bibinfo {author} {\bibfnamefont {S.}~\bibnamefont
  {Bevins}}\ and\ \bibinfo {author} {\bibfnamefont {Y.}~\bibnamefont {Bidav}},\
  }\href@noop {} {\bibinfo {title} {Symmetry-guided constructions of absolutely
  maximally entangled states in five open cases}} (\bibinfo {year} {2026}),\
  \Eprint {https://arxiv.org/abs/2608.05781} {arXiv:2608.05781} \BibitemShut
  {NoStop}%
\bibitem [{\citenamefont {Keevash}(2018)}]{keevash}%
  \BibitemOpen
  \bibfield  {author} {\bibinfo {author} {\bibfnamefont {P.}~\bibnamefont
  {Keevash}},\ }\href@noop {} {\bibinfo {title} {The existence of designs
  {II}}} (\bibinfo {year} {2018}),\ \Eprint {https://arxiv.org/abs/1802.05900}
  {arXiv:1802.05900} \BibitemShut {NoStop}%
\bibitem [{\citenamefont {Pandya}(2026{\natexlab{b}})}]{repo}%
  \BibitemOpen
  \bibfield  {author} {\bibinfo {author} {\bibfnamefont {P.}~\bibnamefont
  {Pandya}},\ }\href@noop {} {\bibinfo {title} {Companion code and data for
  ``{AME} states in composite dimensions beyond product constructions''}}
  (\bibinfo {year} {2026}{\natexlab{b}}),\ \bibinfo {note}
  {\href{https://github.com/palashpandya/ame-constructions-composite}{github.com/palashpandya/ame-constructions-composite}}\BibitemShut
  {NoStop}%
\bibitem [{\citenamefont {Ball}(2012)}]{ball}%
  \BibitemOpen
  \bibfield  {author} {\bibinfo {author} {\bibfnamefont {S.}~\bibnamefont
  {Ball}},\ }\bibfield  {title} {\bibinfo {title} {On sets of vectors of a
  finite vector space in which every subset of basis size is a basis},\ }\href
  {https://doi.org/10.4171/JEMS/316} {\bibfield  {journal} {\bibinfo  {journal}
  {Journal of the European Mathematical Society}\ }\textbf {\bibinfo {volume}
  {14}},\ \bibinfo {pages} {733} (\bibinfo {year} {2012})}\BibitemShut
  {NoStop}%
\bibitem [{\citenamefont {Ball}\ and\ \citenamefont
  {De~Beule}(2012)}]{balldebeule}%
  \BibitemOpen
  \bibfield  {author} {\bibinfo {author} {\bibfnamefont {S.}~\bibnamefont
  {Ball}}\ and\ \bibinfo {author} {\bibfnamefont {J.}~\bibnamefont
  {De~Beule}},\ }\bibfield  {title} {\bibinfo {title} {On sets of vectors of a
  finite vector space in which every subset of basis size is a basis ii},\
  }\href {https://doi.org/10.1007/s10623-012-9658-6} {\bibfield  {journal}
  {\bibinfo  {journal} {Des. Codes Cryptogr.}\ }\textbf {\bibinfo {volume}
  {65}},\ \bibinfo {pages} {5} (\bibinfo {year} {2012})},\ \Eprint
  {https://arxiv.org/abs/1201.5994} {arXiv:1201.5994} \BibitemShut {NoStop}%
\bibitem [{\citenamefont {Rather}\ \emph {et~al.}(2023)\citenamefont {Rather},
  \citenamefont {Ramadas}, \citenamefont {Kodiyalam},\ and\ \citenamefont
  {Lakshminarayan}}]{rather23}%
  \BibitemOpen
  \bibfield  {author} {\bibinfo {author} {\bibfnamefont {S.~A.}\ \bibnamefont
  {Rather}}, \bibinfo {author} {\bibfnamefont {N.}~\bibnamefont {Ramadas}},
  \bibinfo {author} {\bibfnamefont {V.}~\bibnamefont {Kodiyalam}},\ and\
  \bibinfo {author} {\bibfnamefont {A.}~\bibnamefont {Lakshminarayan}},\
  }\bibfield  {title} {\bibinfo {title} {Absolutely maximally entangled state
  equivalence and the construction of infinite quantum solutions to the problem
  of 36 officers of {Euler}},\ }\href
  {https://doi.org/10.1103/PhysRevA.108.032412} {\bibfield  {journal} {\bibinfo
   {journal} {Phys. Rev. A}\ }\textbf {\bibinfo {volume} {108}},\ \bibinfo
  {pages} {032412} (\bibinfo {year} {2023})},\ \Eprint
  {https://arxiv.org/abs/2212.06737} {arXiv:2212.06737} \BibitemShut {NoStop}%
\bibitem [{\citenamefont {Pandya}(2026{\natexlab{c}})}]{pandya46}%
  \BibitemOpen
  \bibfield  {author} {\bibinfo {author} {\bibfnamefont {P.}~\bibnamefont
  {Pandya}},\ }\href@noop {} {\bibinfo {title} {Euler's thirty-six officers
  need not all be entangled: real {AME}(4,6), families and classification}}
  (\bibinfo {year} {2026}{\natexlab{c}}),\ \Eprint
  {https://arxiv.org/abs/2610.16673} {arXiv:2610.16673} \BibitemShut {NoStop}%
\bibitem [{\citenamefont {Bruzda}(2026)}]{bruzdageomagic}%
  \BibitemOpen
  \bibfield  {author} {\bibinfo {author} {\bibfnamefont {W.}~\bibnamefont
  {Bruzda}},\ }\href@noop {} {\bibinfo {title} {Geomagic square representation
  of a real {AME}$(4, 6)$ state}} (\bibinfo {year} {2026}),\ \Eprint
  {https://arxiv.org/abs/2610.16882} {arXiv:2610.16882} \BibitemShut {NoStop}%
\bibitem [{\citenamefont {Chen}\ and\ \citenamefont {Wu}(2003)}]{chenwu2003}%
  \BibitemOpen
  \bibfield  {author} {\bibinfo {author} {\bibfnamefont {K.}~\bibnamefont
  {Chen}}\ and\ \bibinfo {author} {\bibfnamefont {L.-A.}\ \bibnamefont {Wu}},\
  }\bibfield  {title} {\bibinfo {title} {A matrix realignment method for
  recognizing entanglement},\ }\href {https://doi.org/10.26421/QIC3.3-1}
  {\bibfield  {journal} {\bibinfo  {journal} {Quantum Information and
  Computation}\ }\textbf {\bibinfo {volume} {3}},\ \bibinfo {pages} {193}
  (\bibinfo {year} {2003})},\ \Eprint {https://arxiv.org/abs/quant-ph/0205017}
  {arXiv:quant-ph/0205017} \BibitemShut {NoStop}%
\bibitem [{\citenamefont {Bhosale}\ \emph {et~al.}(2013)\citenamefont
  {Bhosale}, \citenamefont {Shuddhodan},\ and\ \citenamefont
  {Lakshminarayan}}]{bhosale2013}%
  \BibitemOpen
  \bibfield  {author} {\bibinfo {author} {\bibfnamefont {U.~T.}\ \bibnamefont
  {Bhosale}}, \bibinfo {author} {\bibfnamefont {K.~V.}\ \bibnamefont
  {Shuddhodan}},\ and\ \bibinfo {author} {\bibfnamefont {A.}~\bibnamefont
  {Lakshminarayan}},\ }\bibfield  {title} {\bibinfo {title} {Using partial
  transpose and realignment to generate local unitary invariants},\ }\href
  {https://doi.org/10.1103/PhysRevA.87.052311} {\bibfield  {journal} {\bibinfo
  {journal} {Phys. Rev. A}\ }\textbf {\bibinfo {volume} {87}},\ \bibinfo
  {pages} {052311} (\bibinfo {year} {2013})},\ \Eprint
  {https://arxiv.org/abs/1301.4082} {arXiv:1301.4082} \BibitemShut {NoStop}%
\bibitem [{\citenamefont {Ramadas}\ and\ \citenamefont
  {Lakshminarayan}(2025)}]{ramadas}%
  \BibitemOpen
  \bibfield  {author} {\bibinfo {author} {\bibfnamefont {N.}~\bibnamefont
  {Ramadas}}\ and\ \bibinfo {author} {\bibfnamefont {A.}~\bibnamefont
  {Lakshminarayan}},\ }\bibfield  {title} {\bibinfo {title} {Local unitary
  equivalence of absolutely maximally entangled states constructed from
  orthogonal arrays},\ }\href {https://doi.org/10.1088/1751-8121/adbf75}
  {\bibfield  {journal} {\bibinfo  {journal} {J. Phys. A: Math. Theor.}\
  }\textbf {\bibinfo {volume} {58}},\ \bibinfo {pages} {125301} (\bibinfo
  {year} {2025})},\ \Eprint {https://arxiv.org/abs/2411.04096}
  {arXiv:2411.04096} \BibitemShut {NoStop}%
\bibitem [{\citenamefont {Tadej}\ and\ \citenamefont
  {{\.Z}yczkowski}(2008)}]{tadej2008defect}%
  \BibitemOpen
  \bibfield  {author} {\bibinfo {author} {\bibfnamefont {W.}~\bibnamefont
  {Tadej}}\ and\ \bibinfo {author} {\bibfnamefont {K.}~\bibnamefont
  {{\.Z}yczkowski}},\ }\bibfield  {title} {\bibinfo {title} {Defect of a
  unitary matrix},\ }\href {https://doi.org/10.1016/j.laa.2008.02.036}
  {\bibfield  {journal} {\bibinfo  {journal} {Linear Algebra and its
  Applications}\ }\textbf {\bibinfo {volume} {429}},\ \bibinfo {pages} {447}
  (\bibinfo {year} {2008})},\ \Eprint {https://arxiv.org/abs/math/0702510}
  {arXiv:math/0702510} \BibitemShut {NoStop}%
\bibitem [{\citenamefont {Ball}(2021)}]{ballqmds}%
  \BibitemOpen
  \bibfield  {author} {\bibinfo {author} {\bibfnamefont {S.}~\bibnamefont
  {Ball}},\ }\bibfield  {title} {\bibinfo {title} {Some constructions of
  quantum {MDS} codes},\ }\href {https://doi.org/10.1007/s10623-021-00846-y}
  {\bibfield  {journal} {\bibinfo  {journal} {Des. Codes Cryptogr.}\ }\textbf
  {\bibinfo {volume} {89}},\ \bibinfo {pages} {811} (\bibinfo {year} {2021})},\
  \Eprint {https://arxiv.org/abs/1907.04391} {arXiv:1907.04391} \BibitemShut
  {NoStop}%
\bibitem [{\citenamefont {Grassl}\ and\ \citenamefont
  {R{\"o}tteler}(2015)}]{grasslroetteler}%
  \BibitemOpen
  \bibfield  {author} {\bibinfo {author} {\bibfnamefont {M.}~\bibnamefont
  {Grassl}}\ and\ \bibinfo {author} {\bibfnamefont {M.}~\bibnamefont
  {R{\"o}tteler}},\ }\bibfield  {title} {\bibinfo {title} {Quantum {MDS} codes
  over small fields},\ }in\ \href {https://doi.org/10.1109/ISIT.2015.7282626}
  {\emph {\bibinfo {booktitle} {Proc. 2015 IEEE Int. Symp. Inf. Theory
  (ISIT)}}}\ (\bibinfo {year} {2015})\ pp.\ \bibinfo {pages} {1104--1108},\
  \Eprint {https://arxiv.org/abs/1502.05267} {arXiv:1502.05267} \BibitemShut
  {NoStop}%
\bibitem [{\citenamefont {Grassl}(2026{\natexlab{a}})}]{grasslodd}%
  \BibitemOpen
  \bibfield  {author} {\bibinfo {author} {\bibfnamefont {M.}~\bibnamefont
  {Grassl}},\ }\href {https://www.codetables.de/QECC/} {\bibinfo {title} {Code
  tables, quantum code constructions}},\ \bibinfo {howpublished} {Stabilizer
  matrices for $[[15,0,8]]_8$, $[[17,0,9]]_8$, $[[18,0,10]]_5$ and
  $[[18,0,10]]_7$} (\bibinfo {year} {2026}{\natexlab{a}})\BibitemShut {NoStop}%
\bibitem [{\citenamefont {Grassl}(2026{\natexlab{b}})}]{grassl13linear}%
  \BibitemOpen
  \bibfield  {author} {\bibinfo {author} {\bibfnamefont {M.}~\bibnamefont
  {Grassl}},\ }\href {https://www.codetables.de/BKLC/BKLC.php?q=9&n=13&k=6}
  {\bibinfo {title} {Bounds on the minimum distance of linear codes:
  {$[13,6,7]_9$}}},\ \bibinfo {howpublished} {Code Tables} (\bibinfo {year}
  {2026}{\natexlab{b}}),\ \bibinfo {note} {extended quadratic-residue
  puncture/shorten construction, accessed 11 December 2026}\BibitemShut
  {NoStop}%
\bibitem [{\citenamefont {Danielsen}(2012)}]{danielsen}%
  \BibitemOpen
  \bibfield  {author} {\bibinfo {author} {\bibfnamefont {L.~E.}\ \bibnamefont
  {Danielsen}},\ }\bibfield  {title} {\bibinfo {title} {On the classification
  of {Hermitian} self-dual additive codes over {GF(9)}},\ }\href
  {https://doi.org/10.1109/TIT.2012.2196255} {\bibfield  {journal} {\bibinfo
  {journal} {IEEE Trans. Inf. Theory}\ }\textbf {\bibinfo {volume} {58}},\
  \bibinfo {pages} {5500} (\bibinfo {year} {2012})},\ \Eprint
  {https://arxiv.org/abs/1106.2428} {arXiv:1106.2428} \BibitemShut {NoStop}%
\bibitem [{\citenamefont {Ezerman}\ \emph {et~al.}(2025)\citenamefont
  {Ezerman}, \citenamefont {Grassl}, \citenamefont {Ling}, \citenamefont
  {{\"O}zbudak},\ and\ \citenamefont {{\"O}zkaya}}]{ezerman2025}%
  \BibitemOpen
  \bibfield  {author} {\bibinfo {author} {\bibfnamefont {M.~F.}\ \bibnamefont
  {Ezerman}}, \bibinfo {author} {\bibfnamefont {M.}~\bibnamefont {Grassl}},
  \bibinfo {author} {\bibfnamefont {S.}~\bibnamefont {Ling}}, \bibinfo {author}
  {\bibfnamefont {F.}~\bibnamefont {{\"O}zbudak}},\ and\ \bibinfo {author}
  {\bibfnamefont {B.}~\bibnamefont {{\"O}zkaya}},\ }\bibfield  {title}
  {\bibinfo {title} {Characterization of nearly self-orthogonal {Quasi-Twisted}
  codes and related quantum codes},\ }\href
  {https://doi.org/10.1109/TIT.2024.3503420} {\bibfield  {journal} {\bibinfo
  {journal} {IEEE Trans. Inf. Theory}\ }\textbf {\bibinfo {volume} {71}},\
  \bibinfo {pages} {499} (\bibinfo {year} {2025})},\ \Eprint
  {https://arxiv.org/abs/2405.15057} {arXiv:2405.15057} \BibitemShut {NoStop}%
\bibitem [{\citenamefont {Firsching}\ and\ \citenamefont {{\v Z}u{\v
  z}i{\'c}}(2026)}]{firschingzuzic2026}%
  \BibitemOpen
  \bibfield  {author} {\bibinfo {author} {\bibfnamefont {M.}~\bibnamefont
  {Firsching}}\ and\ \bibinfo {author} {\bibfnamefont {G.}~\bibnamefont {{\v
  Z}u{\v z}i{\'c}}},\ }\href
  {https://github.com/mo271/formal-conjectures/blob/91bed229b434b68d66f5fd35cdcfee19a79985e8/FormalConjectures/OpenQuantumProblems/35.lean}
  {\bibinfo {title} {{AME}(11,4) graph-state construction}},\ \bibinfo
  {howpublished} {FormalConjectures/OpenQuantumProblems/35.lean} (\bibinfo
  {year} {2026}),\ \bibinfo {note} {source commit
  91bed229b434b68d66f5fd35cdcfee19a79985e8, definitions Gamma\_row and
  graph\_state, theorem yes\_AME\_11\_4}\BibitemShut {NoStop}%
\bibitem [{\citenamefont {Grassl}(2026{\natexlab{c}})}]{grassl15seven}%
  \BibitemOpen
  \bibfield  {author} {\bibinfo {author} {\bibfnamefont {M.}~\bibnamefont
  {Grassl}},\ }\href {https://www.codetables.de/QECC/QECC.php?q=49&n=15&k=0}
  {\bibinfo {title} {Construction of a pure $[[15,0,8]]_7$ stabilizer code}},\
  \bibinfo {howpublished} {Code Tables} (\bibinfo {year}
  {2026}{\natexlab{c}}),\ \bibinfo {note} {explicit symplectic stabilizer
  matrix, updated 21 October 2026, accessed 30 November 2026}\BibitemShut
  {NoStop}%
\end{thebibliography}%
\end{document}